\documentclass[journal]{IEEEtran}
\usepackage{cite}
\usepackage{graphicx}
\usepackage{subfigure}
\usepackage{url}
\usepackage{booktabs}
\usepackage{epsfig}
\usepackage{amsmath}
\usepackage{amsfonts}
\usepackage{amssymb}
\usepackage{mathrsfs}
\usepackage[final,scrtime]{prelim2e}  
\usepackage{verbatim}
\usepackage{algorithm}
\usepackage{algorithmic}
\usepackage{ntheorem}
\usepackage{url}
\usepackage{color}
\usepackage{multirow}     
\usepackage{diagbox}    
\usepackage{array}      
\usepackage{caption}    
\usepackage{colortbl}
\usepackage{longtable}   
\usepackage{xcolor}
\usepackage{xpatch}
\usepackage{lipsum,mwe,cuted}
\usepackage{stfloats}
\usepackage{enumerate}  
\usepackage{amsmath,mathtools}
\usepackage{makecell}

\graphicspath{{./}}
\theorembodyfont{\upshape}
\theoremheaderfont{\rmfamily\itshape}
\theoremseparator{:}

\newtheorem*{pproof}{\hspace{1em}Proof}
\theoremstyle{remark}
\newtheorem{thm}{\hspace{1em}Theorem}

\newcommand{\tabincell}[2]{\begin{tabular}{@{}#1@{}}#2\end{tabula}}

\theoremstyle{remark}

\makeatletter
\def\changeBibColor#1{%
\in@{#1}{}
\ifin@\color{red}\else\normalcolor\fi
}
\xpatchcmd\@bibitem
{\item}
{\changeBibColor{#1}\item}
{}{\fail}
\xpatchcmd\@lbibitem
{\item}
{\changeBibColor{#2}\item}
{}{\fail}
\makeatother
\definecolor{r}{rgb}{1,0,0}
\definecolor{b}{rgb}{0,0,1}
\definecolor{k}{rgb}{0,1,1}

\newtheorem{proposition}{Proposition}

\def\mb{\mathbf}

\def\rm{\textrm}

\renewcommand{\vec}{\mb}    

\begin{document}
\title{MDN-based Probabilistic CKM Learning with Spatially Sparse Data in Dynamic and Uncertain Wireless Environments}
\author{
Zhenjun Dong,  Yong Zeng,~\IEEEmembership{Fellow,~IEEE}, Di Wu, Xingyu Tang, Chen Huang, Wangdong Qi, \\ Cheng-Xiang Wang,~\IEEEmembership{Fellow,~IEEE}
       \thanks{A conference version of this work has been submitted to IEEE VTC-Spring 2027 \cite{Dong2027ProbabilisticCKM}.}
       \thanks{Z. Dong, C. Huang and W. Qi are with the Purple Mountain Laboratories, Nanjing 211111, China. Z. Dong and C. Huang are also with the National Mobile Communications Research Laboratory, Southeast University, Nanjing 210096, China (e-mail: \{dongzhenjun, huangchen\}@pmlabs.com.cn; 13851604661@163.com). }
      \thanks{X. Tang, D. Wu, C.-X. Wang and Y. Zeng are with the National Mobile Communications Research Laboratory, Southeast University, Nanjing 210096, China. D. Wu, C.-X. Wang and Y. Zeng are also with the Purple Mountain Laboratories, Nanjing 211111, China (e-mail: \{213222312, studywudi,  chxwang, yong\_zeng\}@seu.edu.cn). (Corresponding author: Yong Zeng.)}

}

\maketitle
\begin{abstract}
Channel knowledge map (CKM) has emerged as a promising paradigm for environment-aware intelligent wireless networks by providing location-specific prior channel knowledge for wireless communication, localization, and sensing in complex environments. 
However, most existing studies model CKM as a deterministic mapping from each location to a unique channel-knowledge realization, which is insufficient to capture the stochastic nature of wireless channels in dynamic and uncertain environments. 
To overcome this limitation, we propose a probabilistic CKM that characterizes channel knowledge at each user location through a location-conditional distribution. 
Compared with conventional stochastic channel models, the proposed probabilistic CKM is fundamentally different due to the additional conditioning on user location, which leads to lower uncertainty in channel knowledge. 
Furthermore, we investigate the construction problem of the probabilistic CKM from sparse location-channel paired observations. 
This problem poses two key challenges: how to effectively represent the potentially complex location-conditional distributions and how to reliably learn them from sparse location-channel pairs. 
To effectively characterize complex distributions, we adopt a Gaussian mixture model (GMM)-based probabilistic representation with compact and physically interpretable parameters, thereby reformulating CKM construction as learning the mapping from location to distribution parameters. 
We then develop two learning approaches, namely regression for distribution parameters and mixture density network (MDN)-based learning for minimizing the negative log-likelihood (NLL) of the observed location-channel paired data. 
Simulation results show that the probabilistic CKM more accurately characterizes channel statistics than conventional stochastic channel models and improves maximum a posteriori (MAP)-based blind channel estimation performance.
\end{abstract}

\section{Introduction}
The sixth-generation (6G) wireless systems are envisioned to support emerging services such as immersive communications and ubiquitous intelligence, as well as  integrated communication, sensing, and localization\cite{wang2026eit,tataria20216g,xiao2022overview}. 
To achieve these goals, several key enabling technologies have attracted significant research interest, including extremely large-scale multiple-input multiple-output (XL-MIMO)\cite{lu2024tutorial,wang2024tutorial,dong2026near}, integrated sensing and communication (ISAC)\cite{dong2022sensing,11328117}, and artificial intelligence (AI)-empowered wireless networks\cite{saad2019vision,letaief2019roadmap}. 
Benefiting from the ultra-high spatial resolution of XL-MIMO and the development of multimodal sensing technologies, wireless systems can more accurately  perceiving the wireless environment and user states. 
Meanwhile, AI enables wireless systems to learn and exploit environmental knowledge from massive historical data. 
Consequently, future wireless systems are envisioned to transition from conventional environment-unaware designs based primarily on real-time pilot-based channel estimation or online environment sensing, to environment-aware intelligent designs by proactively leveraging both prior environment information and channel knowledge.

Channel knowledge map (CKM) offers a promising paradigm to realize environment-aware wireless systems \cite{zeng2021toward,zeng2024tutorial}. 
A CKM takes the form of a site-specific database or AI model that characterizes location-specific channels based on historical channel observations, such as angles of arrival (AoAs), angles of departure (AoDs), delays, and path gains.  
CKM is fundamentally different from conventional radio maps or radio environment maps (REMs)\cite{zhao2006network,yilmaz2013radio,bi2019engineering}. 
In particular, radio maps/REMs mainly characterize received signal strength or spectrum usage, which heavily depends on the transmitter/receiver (Tx/Rx) configurations and activities, such as the transmit power, number of antennas, receiver sensitivity, etc. 
In contrast, CKM aims to characterize the intrinsic wireless channel properties of the local environment and is decoupled from the Tx/Rx setup or activity \cite{lu2026universal}. Moreover, the term ``channel knowledge'' in CKM emphasizes a richer and multidimensional characterization of the underlying physical channel parameters \cite{ning2026prior}. 
By exploiting CKM, wireless systems can proactively acquire location-specific prior channel information without repeatedly performing real-time environment sensing or channel estimation, which is particularly beneficial for high-dimensional channels in XL-MIMO systems, channels at unvisited locations, and channels associated with non-cooperative nodes. 
Beyond channel acquisition, CKM can also support proactive beam management \cite{wu2023environment,taghavi2023environment}, angle-domain multiple access in cell-free massive MIMO systems \cite{chen2025channelmap}, clutter suppression \cite{xu2026ckm}, channel estimation \cite{jiang2025interference}, integrated communication-sensing-localization functionalities \cite{wei2025localization}.

CKM construction has attracted considerable research attention \cite{xu2024much,ren2026channel,li2023channel,9771802,wang2025beamckm,10791446,11414114,11430217,fu2026ckmdiff,rong20253dckmdiff,11575607,wang2025towards,11494980,11471794}. 
In particular, the data requirements for CKM construction have been examined in \cite{xu2024much}, as well as advances and open challenges \cite{ren2026channel}. 
Early attempts at CKM construction adopted conventional techniques, such as Kriging-based interpolation \cite{li2023channel} and expectation-maximization (EM)-based reconstruction \cite{9771802}, to infer channel knowledge at unsampled locations.  
With the rapid development of AI, CKM construction has gradually evolved toward AI-driven approaches. 
For example, the work in \cite{wang2025beamckm} employed a Transformer-enhanced U-Net to construct beam maps. 
By treating CKM construction as an image inpainting task, \cite{10791446} designed a multi-scale inpainting network based on the Laplacian pyramid.   
Other studies have explored radio frequency radiance-field rendering \cite{11414114} and radio-propagation graph representation learning \cite{11430217}.  
More recently, generative AI has been introduced to further improve the fidelity of CKM reconstruction.
Specifically, CKMDiff was introduced in \cite{fu2026ckmdiff} to capture the underlying distribution of complete CKMs and exploit it as a generative prior.  
This diffusion-based paradigm was further extended to three-dimensional (3D) CKM construction \cite{rong20253dckmdiff}.  
Beyond relying solely on channel measurements, researchers have also incorporated environmental information into CKM construction \cite{wang2025towards,11575607}. 
In addition, a virtual-scatterer-based method was proposed for channel gain map reconstruction by exploiting the underlying multipath propagation structure \cite{11494980}. 
CKM has also been extended to underwater acoustic communications \cite{11471794}.

\begin{figure*}[b]
\centering
\includegraphics[width=0.8\linewidth]{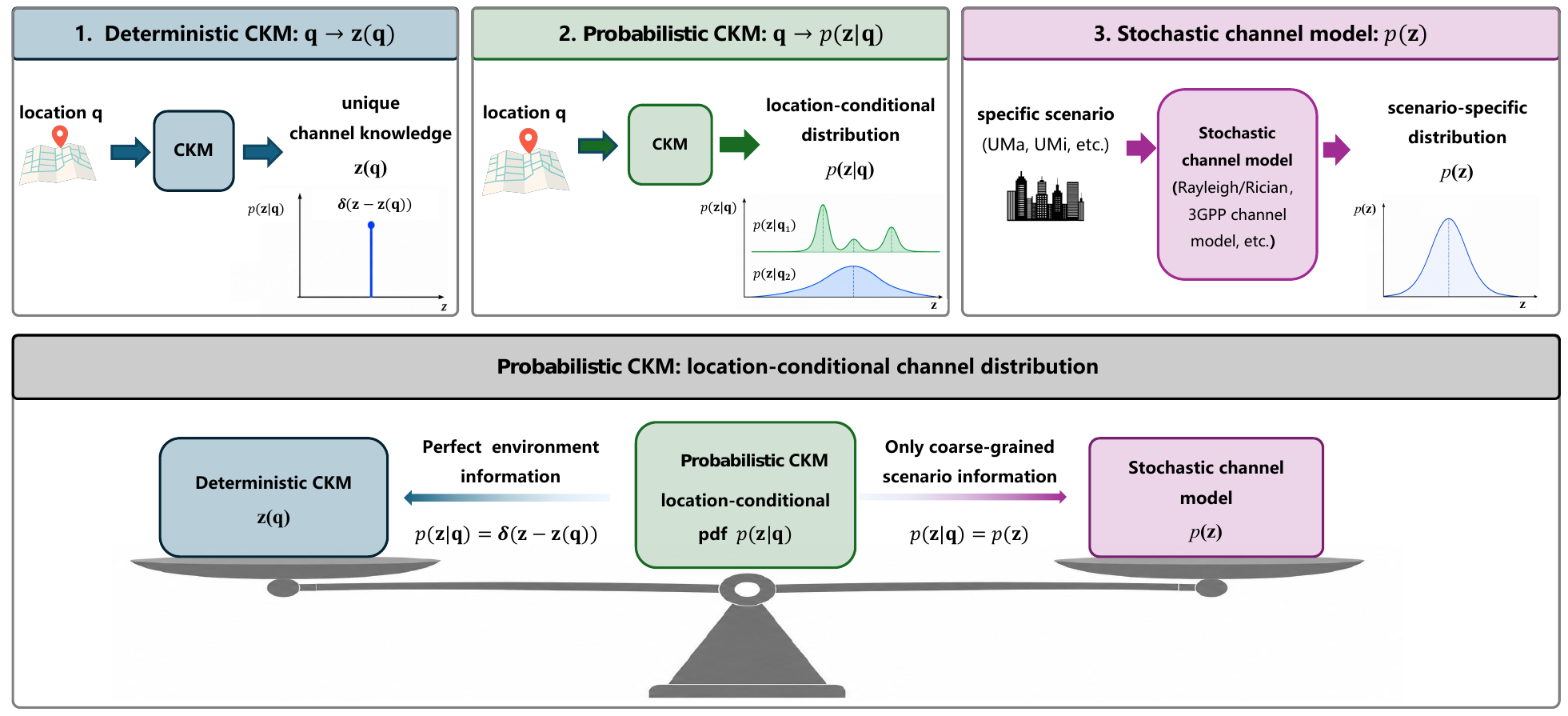}
	\caption{Comparison of the proposed probabilistic CKM with the conventional deterministic CKM and stochastic channel model.}
	\label{systemX1}
\end{figure*}

However, all the aforementioned works adopt deterministic CKM representations, associating each user location with a single realization of channel knowledge. 
Such representations may be problematic for dynamic and typically uncertain wireless environments. 
To account for environmental dynamics in CKM construction, dynamic ray tracing (RT) provides a physics-based approach by updating the positions of moving objects and scatterers \cite{sionna2025}. 
This approach, however, requires accurate environmental information and RT computations at each time slot, resulting in significant computational overhead. 
Alternatively, several data-driven approaches have been proposed to update or predict time-varying CKMs based on real-time observations and/or historical channel data \cite{jiang2025dynamicckm,qi2025novel,10946643}.  
These approaches still focus on tracking or predicting instantaneous channel-knowledge realizations and thus require continuous CKM updates as the environment evolves. 
More importantly, they cannot directly characterize the statistical distribution of possible channel realizations at individual location, leaving the inherent uncertainty induced by dynamic environments. 
Building upon the concept of location-specific channel-knowledge distributions in \cite{wu2025same}, we seek to capture the statistical variations of wireless channels rather than explicitly track instantaneous environmental states or channel realizations.

To this end, we establish a probabilistic CKM framework for dynamic and uncertain wireless environments, 
in which each user location $\vec{q}$ is associated with a location-conditional probability density function (PDF) $p(\vec{z}|\vec{q})$, with $\vec{z}$ denoting the channel-knowledge vector of interest. 
This probabilistic representation naturally captures the stochasticity and uncertainty of wireless channels while characterizing the spatial variation of channel statistics across different locations. 
Fig.~\ref{systemX1} provides a schematic comparison of the probabilistic CKM with deterministic CKMs and conventional stochastic channel models. 
Specifically, a deterministic CKM maps location $\vec q$ to a unique channel-knowledge realization $\vec z(\vec q)$, while conventional stochastic channel models \cite{heath2018foundations,sklar1997rayleigh,3GPPchannel,wang2023pervasive}, such as Rayleigh/Rician and 3GPP channel models, characterize channel statistics based on very coarse propagation scenarios and thus provide scenario-specific channel-knowledge distributions. 
In contrast, the probabilistic CKM provides a refined location-specific channel-knowledge distribution $p(\vec z|\vec q)$, encompassing deterministic CKM and conventional stochastic channel models as two special cases. 
In particular, when the propagation environment is perfectly known such that the channel knowledge is uniquely determined at each location, $p(\vec z|\vec q)$ degenerates to a Dirac delta distribution, i.e., $p(\vec z|\vec q)=\delta(\vec z-\vec z(\vec q))$. 
On the other hand, when only coarse-grained scenario information is available, the location-conditional distribution reduces to conventional stochastic channel statistics without reflecting the local environment around $\mathbf q$, i.e., $p(\vec z|\vec q)=p(\vec z)$. 
Accordingly, the probabilistic CKM provides a unified and flexible representation for jointly characterizing the spatial and temporal variations of channel knowledge. 
The three key contributions of this paper are summarized as follows. 

\begin{itemize}

\item First, we establish a probabilistic CKM for dynamic and uncertain environments, representing channel knowledge at each user location through a location-conditional distribution. 
To obtain a compact yet informative representation of channel knowledge, we characterize it using multipath parameters.  
Based on this path-level representation, the probabilistic CKM is modeled as a mapping from user location to its corresponding conditional distribution of channel knowledge.  
Furthermore, we employ entropy to quantify channel-knowledge uncertainty and analytically show that 
the proposed probabilistic CKM reduces uncertainty compared with conventional stochastic channel models, providing more refined channel priors for downstream communication, sensing, and localization tasks.

\item Next, we investigate probabilistic CKM construction from sparsely sampled location-channel pairs. 
This learning problem is formulated as a conditional generative modeling problem. 
To solve this problem, two key issues need to be addressed: 
(i) how to effectively represent the potentially complex location-conditional distributions and (ii) infer the underlying distributions from limited location-channel pairs. 
To address the first challenge, a Gaussian mixture model (GMM)-based probabilistic representation is adopted, featuring a compact set of 
physically interpretable and spatially learnable parameters. 
Thus, the probabilistic CKM construction amounts to learn a mapping from user location to the corresponding distribution parameters.  
Two learning methods are considered, namely regression for distribution parameters and mixture density network (MDN)-based learning. 
The former learns the location-to-distribution-parameter mapping using pre-estimated distribution parameters as labels, 
whereas the latter directly minimizes the negative log-likelihood (NLL) of the observed samples without requiring such labels.
Furthermore, we investigate maximum a posteriori (MAP)-based blind channel estimation by exploiting the learned probabilistic CKM.
For comparison, we derive an explicit probabilistic formulation of the 3GPP stochastic channel model based on its channel parameter generation procedures. 

\item Finally, simulation results are provided to validate the proposed probabilistic CKM and the two CKM learning methods. 
Analysis of the channel knowledge observations reveals strong location dependence of channel statistics, thereby justifying the location-conditional probabilistic representation of the proposed CKM. 
The results also validate the effectiveness of both learning methods, with the regression method enabling simpler model training and the MDN-based method achieving more accurate distribution learning. 
Furthermore, the proposed probabilistic CKM achieves more refined channel statistics than the conventional 3GPP stochastic channel model. 
Building on this advantage, MAP-based blind channel estimation further validates the benefits of the learned location-specific channel priors, yielding improved channel estimation performance. 
\end{itemize}

The remainder of the paper is organized as follows.
Section II introduces the system model in dynamic environments and the representation of channel knowledge. 
Section III proposes the probabilistic CKM and analyzes its uncertainty. 
Section IV formulates the CKM construction problem, proposes two CKM learning methods, and investigates MAP-based blind channel estimation.  
Section V derives the 3GPP stochastic channel model. 
Section VI presents simulation results to validate the proposed CKM and the two learning methods.
Finally, Section VII concludes this paper.

{\it Notation}:
The transpose, Hermitian transpose, and complex conjugate operation are given by $(\cdot)^T$, $(\cdot)^H$, and $(\cdot)^{*}$, respectively.
$\mathbb{C}^{M\times N}$ and $\mathbb{R}^{M\times N}$ signify the spaces of $M\times N$ complex and real matrices. 
The PDFs of the exponential and lognormal distributions are given by $\text{Exponential}(x;\beta)=\frac1\beta
\exp(-\frac{x}{\beta})$ and $\operatorname{Lognormal}(x;\mu,\sigma^2)=\frac{1}{x\sigma\sqrt{2\pi}}
\exp(-\frac{(\ln x-\mu)^2}{2\sigma^2})$, respectively. 
$\vec{1}_{M\times N}$ represents an $M\times N$ matrix with all entries equal to 1. 
$\mathcal{N}(a,b)$ and
$\mathcal{CN}(a,b)$
denote the real-valued and circularly symmetric
complex Gaussian distributions, respectively. 
$\text{Unif}(a,b)$ denotes the continuous uniform distribution in the interval $[a,b]$.  
$\mathrm{vec}(\cdot)$, $\mathrm{diag}(\cdot)$, and $\dim(\cdot)$ denote the vectorization operation, diagonalization operation, and dimension of a vector, respectively.

\section{System Model}
\subsection{System Model}
\begin{figure}[!h]
\centering
\includegraphics[width=0.75\linewidth]{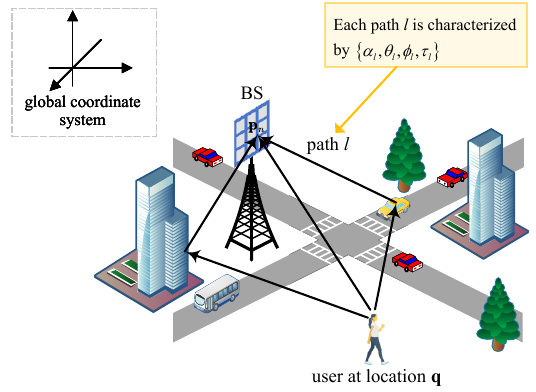}
	\caption{A wireless system in dynamic environment, where moving surrounding objects lead to varying channel realizations even for user at the identical location.}
	\label{system1}
\end{figure}

As shown in Fig.~\ref{system1}, a wireless system in dynamic and uncertain environments is considered, in which a base station (BS) with an $N$-element antenna array at a fixed location serves a user at position $\mathbf q\in\mathbb{R}^{3\times1}$. 
Let $\vec{p}\in\mathbb{R}^{3\times1}$ denote the location of the reference antenna element of the BS antenna array, and let  $\vec{p}_n\in\mathbb{R}^{3\times1}$ denote the location of the $n$-th antenna element, where $n\in\mathcal{N}$ and $\mathcal{N}=\{1,\cdots,N\}$ is the BS antenna index set. 
All spatial locations are defined with respect to (w.r.t.) a common 3D global Cartesian coordinate system. 
For a user located at $\vec{q}$, the time-varying multipath channel impulse response, represented by $\vec{h}(t,\tau)\in\mathbb{C}^{N\times1}$, is expressed as
\begin{equation}\label{h}
    \vec{h}(t,\tau)=\sum_{l=1}^{L(t)}\alpha_l(t)  \vec{a}(\theta_l(t),\phi_l(t))\cdot\delta(\tau-\tau_l(t)),
\end{equation}
 where $L(t)$ is the total number of propagation paths at time $t$;  
$\alpha_l(t)$, $\tau_l(t)$, $\theta_l(t)$ and $\phi_l(t)$ represent the complex-valued gain, propagation delay, the elevation AoA and azimuth AoA associated with the $l$-th path, respectively;  
and $\vec{a}(\theta_l(t),\phi_l(t))\in\mathbb{C}^{N\times1}$ is the array response vector for the $l$-th propagation path, given by
\begin{equation}\label{vector_a_far}
    \vec{a}(\theta_l(t),\phi_l(t))=\bigl[e^{-j\frac{2\pi}{\lambda}(\vec{p}_n-\vec{p})^T\vec{u}(\theta_l(t),\phi_l(t))}\bigl]_{\forall n\in\mathcal{N}},
\end{equation}
where $\lambda$ denotes the signal wavelength, and $\vec{u}(\theta_l(t),\phi_l(t))\in\mathbb{R}^{3\times1}$ denotes the corresponding unit-direction vector of the impinging plane wave. 
Even when the user remains at a fixed location $\vec{q}$, the movement of surrounding objects, such as vehicles and pedestrians, may alter the multipath propagation, resulting in time-varying channel characteristics. 
Moreover, 
the channel varies with the user position \(\vec q\) owing to the spatial variation of the propagation environment. 
Therefore, to capture both the spatial and temporal dependencies of the channel, we express it as $\vec{h}(\vec{q},t,\tau)$.

Existing deterministic CKM is defined as a mapping from location $\vec{q}$ to its corresponding channel-knowledge vector $\vec{z}\in\mathbb{R}^{J\times1}$, where $\vec{z}$ denotes the channel knowledge of interest. 
Specifically, the deterministic CKM is expressed as \cite{zeng2024tutorial}
 \begin{equation}\label{CKM001}
\mathcal{M}: \vec{q}\in\mathbb{R}^{3\times1} \rightarrow \vec{z}\in\mathbb{R}^{J\times 1}.
\end{equation}  

Nevertheless, the deterministic mapping in (\ref{CKM001}) may no longer be adequate for dynamic and uncertain environments, as it assumes that the channel knowledge is uniquely determined by the user location. 
In practice, different channel-knowledge realizations may be observed even at the same location due to environmental variations.
A straightforward approach to accommodating such temporal variations is to incorporate time $t$ as an additional input to the CKM, resulting in a location-time-dependent channel knowledge mapping, given by 
\begin{equation}\label{CKM01}
\mathcal{M}: (\vec{q},t)\in\mathbb{R}^{4\times1} \rightarrow \vec{z}\in\mathbb{R}^{J\times 1}.
\end{equation}

Nevertheless, such a CKM representation in (\ref{CKM01}) poses challenges in its construction and utilization for two main reasons. 
First, the stochastic evolution of the propagation environment makes it difficult for the location-time mapping learned from historical observations to generalize to future channel realizations. 
Second, maintaining such a mapping requires continuously acquiring new observations and updating the CKM to track the evolving environment, resulting in considerable data acquisition and maintenance overhead. 
These limitations motivate a more general CKM representation suitable for dynamic and uncertain environments, as discussed in Section III.

\subsection{Channel Knowledge Representation}
To develop a CKM capable of characterizing dynamic environments, 
 we first need to determine how the channel knowledge $\vec z$ should be represented. 
Directly using the raw channel response $\mathbf h(\mathbf q,t,\tau)$ as channel knowledge is generally undesirable for CKM. 
Due to the time-dispersive characteristic of channel $\mathbf h(\mathbf q,t,\tau)$, the raw channel response is typically high-dimensional, resulting in  considerable storage and computational overhead. 
Moreover, it strongly depends on specific Tx/Rx configurations, such as the number of antennas and array architecture, making such channel knowledge difficult to reuse across heterogeneous devices. 
Therefore, a more compact and transferable representation of channel knowledge is desirable for CKM, which can also facilitate cross-device and cross-task channel knowledge transfer, as investigated in universal CKM \cite{lu2026universal}.

To this end, we adopt a path-level representation in which channel knowledge is characterized by the parameters of individual propagation paths. 
According to the channel model in (\ref{h}), each path is specified by its complex-valued gain, delay, and angles. 
For the complex-valued gain, we preserve only its power, as its phase is highly sensitive to minor variations in propagation distance and the Tx and Rx phase references, limiting its stability and reusability as channel knowledge. 
Accordingly, the channel-knowledge vector $\vec{z}$ corresponding to each propagation path is defined as
\begin{equation}\label{z_far}
\mathbf{z}=\left[|\alpha|^2,\tau,\theta,\phi\right]^T.
\end{equation} 

Each path is treated as an individual channel-knowledge vector $\mathbf z$, rather than concatenating the parameters of all paths into a single channel-knowledge vector.
This avoids directly modeling the high-dimensional joint distribution of the parameters of all propagation paths, thereby reducing the complexity of probabilistic modeling and learning. 
Compared with the raw channel response, the proposed path-level representation provides a compact characterization of the essential multipath propagation characteristics and facilitates channel-knowledge reuse across different Tx/Rx configurations.

\section{CKM for Dynamic Environments}

\begin{figure}[!h] 
  \centering
  \includegraphics[width=0.85\columnwidth]{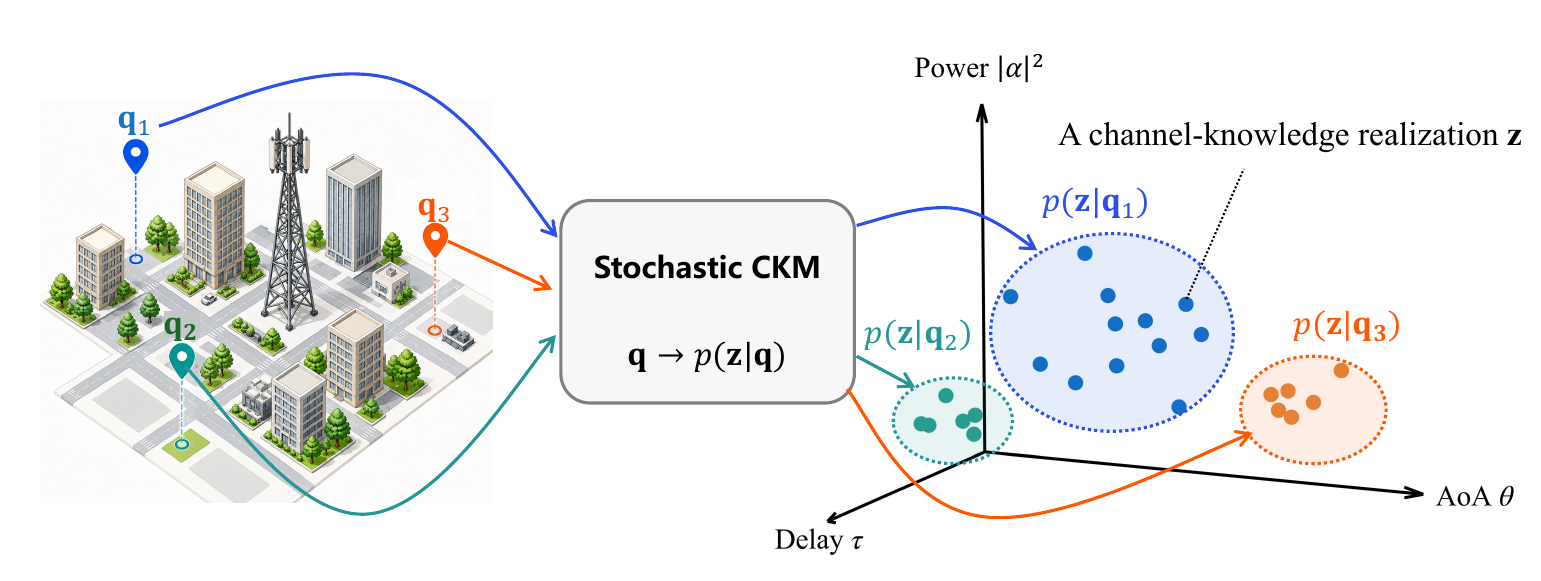}
  \caption{The proposed probabilistic CKM in terms of location-conditional distribution $p(\vec{z}|\vec{q})$.}
  \label{CKM2}
\end{figure}

\begin{figure*}[b]
  \centering
  \includegraphics[width=0.8\textwidth]{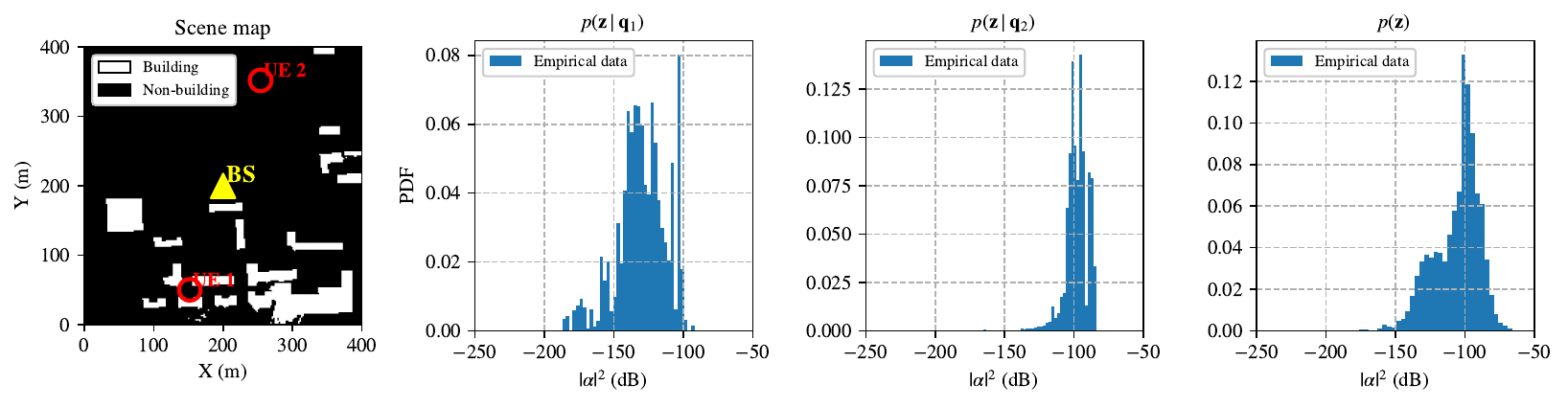}
  \caption{Comparison of the location-conditional distributions $p(\mathbf{z}|\mathbf{q}_1)$ and $p(\mathbf{z}|\mathbf{q}_2)$ with the unconditional distribution $p(\mathbf{z})$, where $H(\mathbf{z}|\mathbf{q}_1)=3.47$, $H(\mathbf{z}|\mathbf{q}_2)=3.78$, and $H(\mathbf{z})=4.13$.}
  \label{CKM_vs_traditional}
\end{figure*}

Based on the path-level channel-knowledge representation in (\ref{z_far}), we establish a probabilistic CKM for dynamic and uncertain environments.
Different from the deterministic CKM in (\ref{CKM001}), the probabilistic CKM characterizes the possible channel-knowledge realizations at a given location through their location-conditional distribution. 
Specifically, it establishes a mapping from each user location $\vec q$ to its corresponding location-conditional distribution $p(\vec z|\vec q)$, i.e.,
\begin{equation}\label{CKMX01}
\mathcal{M}: \vec q 
\rightarrow p(\vec z|\vec q). 
\end{equation}

Fig.~\ref{CKM2} provides an intuitive illustration of the proposed probabilistic CKM in (\ref{CKMX01}), where three components of $\mathbf z$, namely, $[|\alpha|^2,\tau,\theta]^T$, are selected for visualization. 
It shows that each location $\vec q$ is associated with a conditional distribution $p(\vec z|\vec q)$, with each point 
corresponding to a possible realization of channel knowledge $\vec z$. 
In this way, the probabilistic CKM represents channel at each location in a probabilistic manner, capturing both the range of potential realizations and the probability of their occurrence through $p(\vec z|\vec q)$, instead of assigning a unique realization as in deterministic CKM. 
Once learned, the probabilistic CKM can offer location-specific prior distributions of channel knowledge, that can be exploited in subsequent wireless applications, including environment-aware communication, sensing, and localization.

Conventional stochastic channel models generally describe channel knowledge using an unconditional probability distribution, represented by  $p(\mathbf{z})$, which can be obtained from channel samples collected across the entire region or propagation scenario. 
In comparison, the probabilistic CKM describes location-specific propagation characteristics using the location-conditional distribution  $p(\mathbf{z}|\mathbf{q})$. 
The relationship between $p(\vec{z})$ and $p(\vec{z}|\vec{q})$ is given by
\begin{equation}\label{distribution_90}
p(\mathbf{z})
=
\int p(\mathbf{z}|\mathbf{q})p(\mathbf{q})\,d\mathbf{q}.
\end{equation}
To quantitatively assess the uncertainty of these two distributions, we adopt differential entropy as the evaluation metric.  
In particular, the differential entropies of $p(\mathbf{z}|\mathbf{q})$ and $p(\mathbf{z})$ are given by, respectively,
\begin{equation}\label{E}
H(\mathbf{z}|\mathbf{q}) 
= - \int p(\mathbf{z}|\mathbf{q}) \log p(\mathbf{z}|\mathbf{q}) \, d\mathbf{z},  
\end{equation}
\vspace{-0.3cm}
\begin{equation}\label{E2}
H(\mathbf{z}) 
= - \int p(\mathbf{z}) \log p(\mathbf{z}) \, d\mathbf{z}.
\end{equation}

The following theorem establishes the relationship between $H(\mathbf{z}|\mathbf{q}) $ in (\ref{E}) and $H(\mathbf{z})$ in (\ref{E2}).

\begin{thm}\label{lemma01}
If the channel knowledge $\mathbf z$ and user location $\mathbf q$ are statistically dependent, then 
\begin{equation}
\mathbb{E}_{\mathbf{q}}\left[H(\mathbf{z}|\mathbf{q})\right]<H(\mathbf{z}).
\end{equation}
\end{thm}
\begin{pproof}
Please refer to Appendix~\ref{AA}.
    $\hfill\blacksquare$
\end{pproof}

Theorem~\ref{lemma01} demonstrates that incorporating user location as conditioning information reduces the uncertainty in channel knowledge.
This can be attributed to the fact that conventional stochastic channel models aggregate channel knowledge from different locations with heterogeneous propagation conditions, while the probabilistic CKM characterizes the location-specific propagation characteristics at individual locations. 
Therefore, the probabilistic CKM offers a more informative statistical representation of channel knowledge with lower uncertainty.

Fig.~\ref{CKM_vs_traditional} presents two location-conditional distributions $p(\mathbf{z}|\mathbf{q}_1)$ and $p(\mathbf{z}|\mathbf{q}_2)$, together with the unconditional distribution $p(\mathbf{z})$. 
The channel observations at each location are generated via RT at a carrier frequency of 3.5 GHz, conducted for each time slot in a representative scenario selected from the CKMImageNet dataset \cite{wu2025ckmimagenet}, 
with dynamic scatterers varying across time slots. 
The observations are aggregated over time at each location to characterize $p(\mathbf{z}|\mathbf{q})$, while those across all locations and time slots are aggregated to characterize $p(\mathbf{z})$.  
For clarity, only the path power $|\alpha|^2$ in dB is shown in Fig.~\ref{CKM_vs_traditional}. 
Fig.~\ref{CKM_vs_traditional} shows that the channel-knowledge observations at locations $\mathbf{q}_1$ and $\mathbf{q}_2$ exhibit distinct channel characteristics. 
Moreover, the entropies of the path power at locations $\vec{q}_1$ and $\vec{q}_2$ computed from the empirical channel observations are $H(\mathbf{z}|\mathbf{q}_1)=3.47$ and $H(\mathbf{z}|\mathbf{q}_2)=3.78$, respectively, both of which are smaller than the unconditional entropy $H(\mathbf{z})=4.13$. 
These results illustrate the strong location dependence of channel knowledge and demonstrate that if properly learned, the probabilistic CKM can significantly reduce the uncertainty in channel knowledge relative to conventional stochastic channel models.

\section{Learning Probabilistic CKM}

\subsection{Problem Formulation}

The probabilistic CKM construction aims to learn the location-conditional distribution $p(\vec{z}|\vec{q})$ for all user locations  $\vec{q}\in\mathcal{Q}$, where $\mathcal{Q}$ denotes the BS coverage region. 
To achieve this objective, two key challenges need to be addressed: i) how to develop an effective representation for the potentially complex location-conditional distributions $p(\mathbf{z}|\mathbf{q})$ and ii) how to learn these distributions across the target region using sparsely sampled location-channel pairs. 
Although abundant channel-knowledge pairs at each location would enable direct learning of $p(\mathbf{z}|\mathbf{q})$, densely collecting such observations 
throughout the entire region is impractical due to the substantial channel acquisition overhead. 
Consequently, available observations are typically restricted to a limited number of samples at sparsely sampled locations, posing challenges for learning the location-dependent distributions across the whole target region.


To characterize the available observations, we consider a dataset of location-channel pairs, given by
\begin{equation}\label{dataset_S}
\mathcal S=\{(\mathbf q_i,\mathbf z_i)\}_{i=1}^{N_s},
\end{equation}
where $\mathbf q_i\in\mathcal Q$ and $\mathbf z_i$ denote the location and corresponding channel-knowledge realization of the $i$-th observation, respectively, and $N_s$ is the total number of observations.
Different observations may share the same location but correspond to different channel-knowledge realizations due to environmental dynamics. 
Using the dataset $\mathcal{S}$ defined in (\ref{dataset_S}), we formulate the probabilistic CKM construction problem as follows.

{\bf P1:}
Given the dataset $\mathcal S$ in (\ref{dataset_S}),  
learn the probabilistic CKM in terms of $p(\mathbf z|\mathbf q)$ for all $\mathbf q\in\mathcal Q$.   

Since Problem {\bf P1} focuses on learning the distribution $p(\mathbf z|\mathbf q)$, it can be naturally cast as a conditional generative learning task,  with $\mathbf q$ acting as the input condition and $\mathbf z$ being the target variable to be generated. 
Specifically, a conditional generative model $p_{\boldsymbol\theta}(\mathbf z|\mathbf q)$ is considered, parameterized by $\boldsymbol\theta\in\Theta$, with  $\Theta$ denoting the parameter space. 
The model is trained by minimizing the discrepancy between $p_{\boldsymbol\theta}(\mathbf z|\mathbf q)$ and the ground-truth, generally unknown distribution $p(\mathbf z|\mathbf q)$. 
Adopting the Kullback--Leibler (KL) divergence as the discrepancy metric, we formulate the learning problem as follows
\begin{equation}
\min_{\boldsymbol\theta\in\Theta}\quad
\mathbb E_{p(\mathbf q)}
\left[
d_{\mathrm{KL}}\left(
p(\mathbf z|\mathbf q)
\|
p_{\boldsymbol\theta}(\mathbf z|\mathbf q)
\right)
\right],
\label{eq:learning_objective}
\end{equation}
where $d_{\text{KL}}(\cdot)$ denotes the KL divergence. 
By expanding the KL divergence in (\ref{eq:learning_objective}), we have  
$d_{\text{KL}}
\!\left(
p(\mathbf z|\mathbf q)
~\|~
p_{\boldsymbol\theta}(\mathbf z|\mathbf q)
\right)
=\mathbb E_{p(\mathbf z|\mathbf q)}
\left[\log \frac{p(\mathbf z|\mathbf q)}{p_{\boldsymbol\theta}(\mathbf z|\mathbf q)}\right]=
\mathbb E_{p(\mathbf z|\mathbf q)}
$
$[\log p(\mathbf z|\mathbf q)]-\mathbb E_{p(\mathbf z|\mathbf q)}
[\log p_{\boldsymbol\theta}(\mathbf z|\mathbf q)]$, 
where
$\mathbb E_{p(\mathbf z|\mathbf q)}
\!
\left[\log p(\mathbf z|\mathbf q)\right]$
is independent of
$\boldsymbol\theta$.
Therefore,
(\ref{eq:learning_objective})
is equivalent to
\begin{equation}
\min_{\boldsymbol\theta\in\Theta}\quad
-\mathbb E_{p(\mathbf q)}
\left[
\mathbb E_{p(\mathbf z|\mathbf q)}
\left[
\log p_{\boldsymbol\theta}(\mathbf z|\mathbf q)
\right]
\right].
\label{eq:mle}
\end{equation}

Since the ground-truth conditional distribution $p(\mathbf z|\mathbf q)$ is unknown, the expectation in (\ref{eq:mle}) cannot be evaluated directly. 
Instead, using the dataset $\mathcal S$, 
we approximate the objective in (\ref{eq:mle}) by the empirical average over the observed location-channel pairs $(\mathbf q,\mathbf z)\in\mathcal S$. 
Accordingly, (\ref{eq:mle}) can be reformulated as minimizing the empirical NLL, given by 
\begin{equation}
\min_{\boldsymbol\theta\in\Theta}\quad
-\frac{1}{N_s}
\sum_{(\mathbf q,\mathbf z)\in\mathcal S}
\log p_{\boldsymbol\theta}(\mathbf z|\mathbf q).
\label{eq:nll}
\end{equation}

To solve the learning problem in (\ref{eq:nll}), two key issues remain to be addressed:  
(i) How should the location-conditional model $p_{\boldsymbol\theta}(\mathbf z|\mathbf q)$ be represented?  
(ii) How should the model parameters $\boldsymbol\theta$ be optimized to minimize the empirical NLL in (\ref{eq:nll})?  
These two issues will be addressed in the following subsections.

\subsection{Conditional Distribution Representation}
\begin{figure}[!h] 
  \centering
  \subfigure[]{
  \includegraphics[width=0.85\columnwidth]{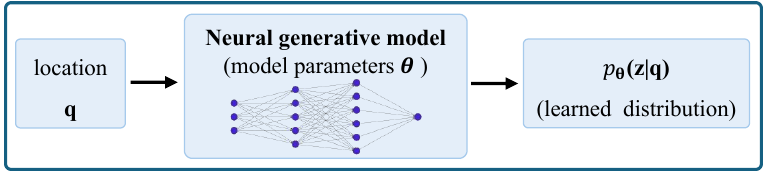}}
   \subfigure[]{
  \includegraphics[width=0.85\columnwidth]{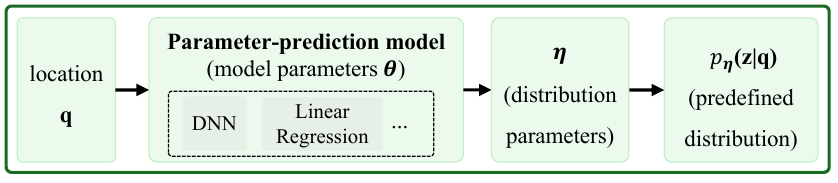}}
  \caption{Two approaches to representing $p_{\boldsymbol\theta}(\mathbf z|\mathbf q)$: (a) model-free representation; (b) model-based representation.}
  \label{CKM_vs_traditional20}
\end{figure}

The first step in addressing Problem \textbf{P1} is to determine a suitable representation of 
$p_{\boldsymbol\theta}(\mathbf z|\mathbf q)$.
In general, existing representation approaches are classified into two categories, namely model-free and model-based representations, as illustrated in Fig.~\ref{CKM_vs_traditional20}. 
For the model-free representation in Fig.~\ref{CKM_vs_traditional20}(a), 
neural generative networks parameterized by trainable parameters $\boldsymbol\theta$ are adopted to directly learn the location-conditional distribution, i.e., $
p_{\boldsymbol\theta}(\mathbf z|\mathbf q)
\approx
p(\mathbf z|\mathbf q)$. 
Such a representation can be realized through implicit generative models that generate samples from latent variables, or explicit neural density models that directly parameterize the conditional density. 
In contrast, the model-based representation in Fig.~\ref{CKM_vs_traditional20}(b) adopts a predefined probabilistic structure, whose distribution parameters are predicted from user location.
Specifically, the distribution parameters $\boldsymbol\eta$ are obtained through a prediction model, i.e., $\boldsymbol\eta=f_{\boldsymbol\theta}(\mathbf q)$.  
The resulting distribution $p_{\boldsymbol\eta}(\mathbf z|\vec{q})$ serves as an approximation of the true distribution $p(\mathbf z|\mathbf q)$, i.e., $p_{\boldsymbol\eta}(\mathbf z|\mathbf q) \approx p(\mathbf z|\mathbf q)$. 
The parameter-prediction model can be implemented using various methods, such as linear regression, deep neural networks (DNNs), and so on.
For example, when a GMM is adopted, $\boldsymbol\eta$ consists of the mixture weights, mean vectors, and covariance matrices at location $\vec q$. 
The fundamental difference between the two representations lies in whether the probabilistic structure is predefined.

Although model-free representations offer strong representation capability for complex conditional distributions, their model design and training are challenging because the learned model must represent a valid probability distribution. 
In particular, explicit density models need to ensure nonnegativity and normalization. 
Moreover, model-free representations typically require large-scale training datasets, involve high computational complexity, and provide limited physical interpretability. 
In contrast, model-based representations adopt a predefined probabilistic structure that naturally ensures a valid probability distribution and is characterized by a compact set of physically meaningful parameters. 
Since CKM construction fundamentally aims to capture how channel knowledge distributions vary over space, a compact, physically meaningful, and spatially learnable representation is desired. Therefore, we focus on the model-based representation. 

In particular, we adopt a GMM to characterize the location-conditional distribution. 
GMM offers a flexible and widely used probabilistic framework for capturing complex and multi-modal channel statistics \cite{redner1984mixture}. 
Specifically, the GMM distribution is expressed as a weighted sum of $I$ Gaussian components: 
\begin{equation}\label{GMM}
\begin{aligned}
p_{\boldsymbol\eta}(\mathbf{z}|\mathbf{q}) = \sum_{i=1}^{I} \rho_i \, \mathcal{N}\big(\mathbf{z} ;  \boldsymbol{\mu}_i, \boldsymbol{\Sigma}_i \big)= \sum_{i=1}^{I} \rho_i \frac{e^{ -\frac{1}{2} \left(\mathbf{z} - \boldsymbol{\mu}_i\right)^T 
\boldsymbol{\Sigma}_i^{-1} 
\left(\mathbf{z} - \boldsymbol{\mu}_i\right) }}{(2\pi)^{\frac{J}{2}} \left|\boldsymbol{\Sigma}_i\right|^{\frac{1}{2}}},
\end{aligned}
\end{equation}
where $I$ is a tunable parameter; $\rho_i$ represents the mixture weight of the $i$-th Gaussian component, subject to $\sum_{i=1}^{I} \rho_i = 1$; 
and $\boldsymbol{\mu}_i\in\mathbb{R}^{J\times 1}$ and $\boldsymbol{\Sigma}_i\in\mathbb{R}^{J\times J}$ are the mean vector and covariance matrix of the $i$-th component, respectively. 
Accordingly, the GMM is fully characterized by the parameter vector
\begin{equation}\label{GMM501}
\boldsymbol\eta \triangleq
\left[
\begin{array}{c}
\rho_i\\
\boldsymbol\mu_i\\
\mathrm{vec}(\boldsymbol\Sigma_i)
\end{array}
\right]_{i=1}^{I}.
\end{equation}

By taking advantage of the symmetry of $\boldsymbol{\Sigma}_{i}$,
we have $\dim(\boldsymbol\eta)=\bigl( \frac{J^2 + 3J + 2}{2} \bigl) I$. 
If $\boldsymbol{\Sigma}_{i}$ is further assumed to be diagonal, 
$\dim(\boldsymbol\eta)$ reduces to $(2J + 1)I$. 
Consequently, under the model-based representation, the probabilistic CKM in (\ref{CKMX01}) amounts to learning a mapping from user locations to the corresponding distribution parameters, which is expressed as
\begin{equation}\label{GMM01}
\mathcal{M}: \mathbf{q} \rightarrow  \boldsymbol\eta.
\end{equation}

\subsection{CKM Construction Framework}\label{Framework}
\begin{figure}[!h] 
  \centering
  \includegraphics[width=0.93\columnwidth]{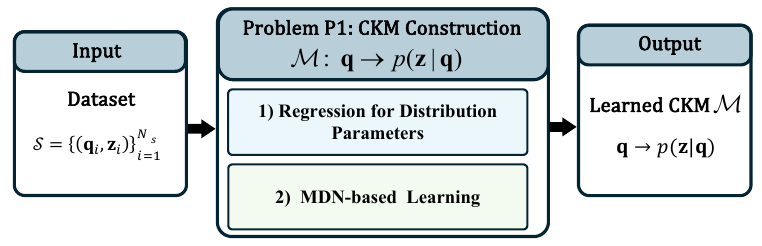}
  \caption{Overall construction framework of the proposed probabilistic CKM.}
  \label{train}
\end{figure}
Building upon the GMM-based representation, the next step in solving Problem \textbf{P1} is to learn the mapping in (\ref{GMM01}) using sparse location-channel pairs. 
The overall framework for constructing the proposed probabilistic CKM is illustrated in Fig.~\ref{train}. 
Specifically, we consider two learning methods, namely regression for distribution parameters and MDN-based learning. 
In the former, the distribution parameters are first estimated and then used as regression targets to learn the location-to-distribution-parameter mapping. 
In contrast, the latter directly learns the mapping from the channel samples by minimizing their average NLL, without requiring pre-estimated distribution parameters. 
The two learning methods are detailed below.

\subsubsection{Regression for distribution parameters}
\begin{figure*}[b] 
  \centering
  \subfigure[]{
  \includegraphics[width=0.9\textwidth]{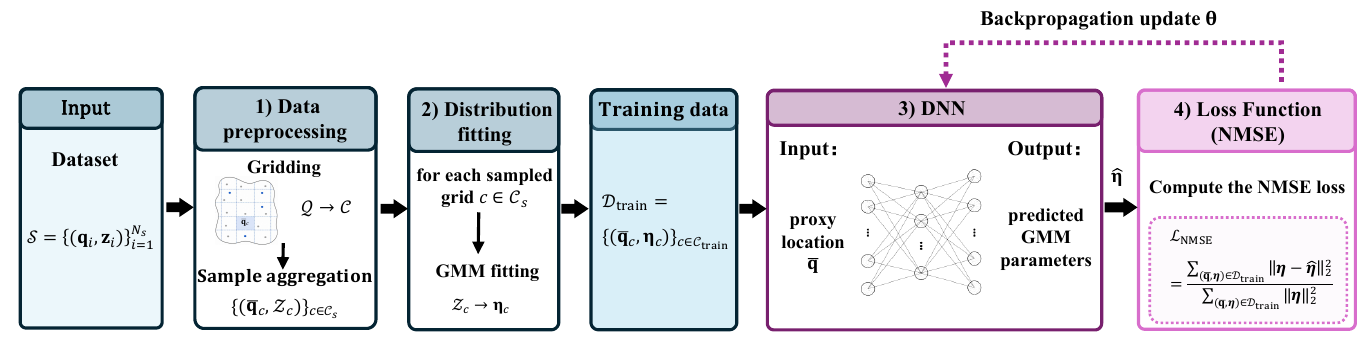}}
   \subfigure[]{
  \includegraphics[width=0.9\textwidth]{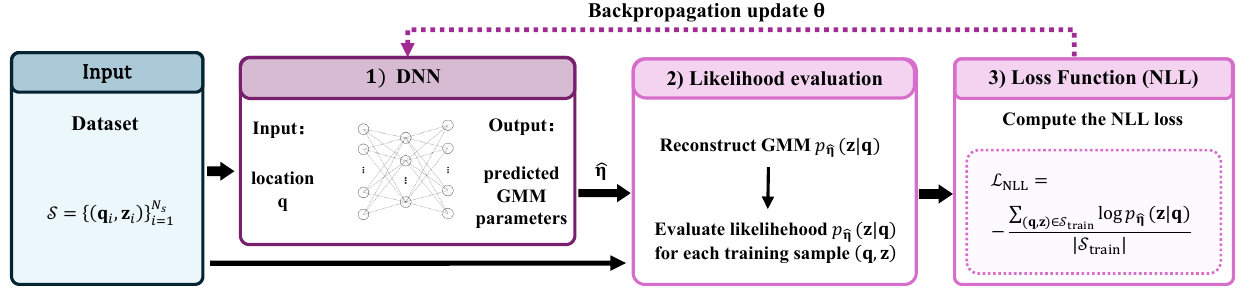}}
  \caption{Two CKM construction methods: (a) regression for distribution parameters; (b) MDN-based learning.}
  \label{CKM_vs_traditional0}
\end{figure*}

The framework of the regression method for distribution parameters is illustrated in Fig.~\ref{CKM_vs_traditional0}(a). 
First, to pool samples from nearby locations for distribution fitting, the region of interest $\mathcal Q$ is partitioned into a set of grid cells, denoted by $\mathcal{C}$. 
Each grid $c$ is represented by a proxy location $\bar{\vec{q}}_c$, assuming that the channel-knowledge distributions within the same grid are approximately identical.  
Let $\mathcal C_s\subseteq\mathcal C$ denote the subset of grids containing samples from $\mathcal S$.
For each grid $c\in\mathcal C_s$, 
let $\mathcal I_c$ denote the set of indices of
samples whose locations fall within grid $c$,
and 
$\mathcal Z_c=\{\vec z_i\}_{i\in\mathcal I_c}$
the corresponding channel-knowledge observations. 
For each grid $c$, the GMM parameters are estimated by maximizing the likelihood of the observations in $\mathcal Z_c$, given by
\begin{equation}
\boldsymbol\eta_c
=
\arg\max_{\boldsymbol\eta\in\Omega}\enspace
\sum_{\vec z\in\mathcal Z_c}
\log\left(
\sum_{i=1}^{I}
\rho_i\mathcal N(\vec z;\boldsymbol\mu_i,\boldsymbol\Sigma_i)
\right), \forall c\in\mathcal C_s
\end{equation}
where $\Omega$ denotes the feasible
parameter space satisfying $\rho_i\geq0$,
$\sum_{i=1}^{I}\rho_i=1$, and $\boldsymbol\Sigma_i\succ0$.
The above problem is solved approximately using the EM algorithm. 

Based on the estimated GMM parameters, a location–distribution-parameter paired dataset is constructed as $\mathcal D=\{(\bar{\vec q}_c,\boldsymbol\eta_c)\}_{ c\in\mathcal C_s}$.
 Let $\mathcal D_{\text{train}}
=\{(\bar{\vec q}_c,\boldsymbol\eta_c)\}_{c\in\mathcal C_{\text{train}}}$
denote the training dataset, where
$\mathcal C_{\text{train}}\subset\mathcal C_s$
is the set of training grid indices.
Various regression methods can be employed to learn this mapping, such as DNN, K-nearest neighbors, random forest, and linear regression. 
As shown in Fig.~\ref{CKM_vs_traditional0}(a), a DNN is adopted as a representative regression model to predict the GMM parameters, given by 
$\hat{\boldsymbol\eta}=f_{\boldsymbol\theta}(\bar{\vec q})$.
To ensure valid GMM parameters, the predicted parameters are constrained to satisfy $\hat{\boldsymbol\eta}\in\Omega$. 
The DNN is then trained by minimizing the normalized mean squared error (NMSE) between the predicted parameters $\hat{\boldsymbol\eta}$ and the estimated parameters $\boldsymbol\eta$ over the training locations, given by
\begin{equation}\label{NMSE}
\mathcal L_{\text{NMSE}}
=\frac
{\sum_{(\bar{\vec q},\boldsymbol\eta)\in\mathcal{D}_{\text{train}}}
\left\|
\boldsymbol\eta
-
\hat{\boldsymbol\eta}
\right\|_2^2}
{\sum_{(\bar{\vec q},\boldsymbol\eta)\in\mathcal{D}_{\text{train}}}
\left\|
\boldsymbol\eta
\right\|_2^2}.
\end{equation}
The construction procedure is summarized in Algorithm~\ref{alg:regression}.

\begin{algorithm}[!h]
\caption{Regression for distribution parameters}
\label{alg:regression}
\begin{algorithmic}[1]
\STATE \textbf{Input:} Dataset $\mathcal S$,
number of Gaussian components $I$.
\STATE Partition target region $\mathcal Q$ into grids $\mathcal C$.
\STATE For each grid $c\in\mathcal C_s$, collect channel observations $\mathcal Z_c$
and estimate GMM parameters $\boldsymbol\eta_c$
using the EM algorithm.
\STATE  Construct the training dataset $\mathcal D_{\text{train}}
=\{(\bar{\vec q}_c,\boldsymbol\eta_c)\}_{ c\in\mathcal C_{\text{train}}}$.
\STATE Initialize the DNN parameters
$\boldsymbol\theta$.
\WHILE{not converged}
    \STATE Predict $\hat{\boldsymbol\eta}
    =f_{\boldsymbol\theta}(\bar{\vec q})\in\Omega$
    for training locations.
    \STATE Compute the NMSE loss $\mathcal L_{\mathrm{NMSE}}$
    in (\ref{NMSE}).
    \STATE Update $\boldsymbol\theta$
    via backpropagation.
\ENDWHILE
\STATE \textbf{Output:} Model parameter 
$\boldsymbol\theta$.
\end{algorithmic}
\end{algorithm}

\subsubsection{MDN-based learning}
Fig.~\ref{CKM_vs_traditional0}(b) illustrates the overall architecture of the MDN-based learning approach.
Unlike regression for distribution parameters, 
the MDN-based learning method requires neither spatial discretization nor pre-estimated distribution parameters as training labels. 
Instead, it directly utilizes the given dataset $\mathcal{S}$ for end-to-end model training.

For a fair comparison, the MDN is trained using the same location-channel pairs as those used in the regression method. 
Specifically, the training dataset is defined as
$\mathcal S_{\text{train}}=\{(\vec q_i,\vec z_i)\}_{i\in\mathcal I_{\text{train}}}$ 
with 
$\mathcal I_{\text{train}}=\bigcup_{c\in\mathcal C_{\text{train}}}\mathcal I_c$. 
Given each training pair $(\vec q,\vec z)\in\mathcal S_{\text{train}}$, the MDN takes the location $\vec q$ as input and outputs the estimated distribution parameter vector $\hat{\boldsymbol\eta}=f_{\boldsymbol\theta}(\vec q)$, with $\boldsymbol\theta$ representing the MDN trainable parameters. 
To ensure valid distribution parameters, the MDN applies a softmax function to normalize the mixture weights and constrains the diagonal elements of the covariance matrices to be positive. 
The predicted ${\hat{\boldsymbol\eta}}$ determines the location-conditional distribution $p_{\hat{\boldsymbol\eta}}(\vec z|\vec q)$,
under which the likelihood of each observed location–channel pair $(\vec{q}, \vec z)$ is evaluated. 
The MDN parameters $\boldsymbol\theta$ are then optimized to minimizing the average NLL over the training dataset. Substituting $\hat{\boldsymbol\eta}=f_{\boldsymbol\theta}(\vec q)$ into (\ref{eq:nll}), the resulting training objective is given by
\begin{equation}\label{NLL}
\mathcal{L}_{\text{NLL}}=-\frac{1}{|\mathcal{S}_{\text{train}}|}
\sum_{(\vec{q},\vec{z})\in\mathcal{S}_{\text{train}}}
\log
p_{f_{\boldsymbol\theta}(\vec q)}
\left(
\mathbf z | \vec{q}
\right).
\end{equation}

The network parameters $\boldsymbol\theta$ are iteratively
updated through backpropagation to minimize
$\mathcal L_{\mathrm{NLL}}$.  
In this way, the MDN jointly learns the mixture weights,
mean vectors, and covariance matrices directly from
the observed location-channel knowledge pairs, 
without requiring separately estimated GMM parameters
as training labels.
Once trained, the MDN can directly predict the
location-conditional distribution
$p_{\hat{\boldsymbol\eta}}(\mathbf z|\mathbf q)$
for any location $\mathbf q$. 
The procedure of MDN-based probabilistic CKM construction is summarized in
Algorithm~\ref{alg:mdn}.

\begin{algorithm}[!h]
\caption{MDN-based Learning}
\label{alg:mdn}
\begin{algorithmic}[1]
\STATE \textbf{Input:} Dataset $\mathcal S_{\text{train}}$,
number of Gaussian components $I$.
\STATE Initialize the MDN parameters
$\boldsymbol\theta$.
\WHILE{not converged}
    \STATE Predict GMM parameters
    $\hat{\boldsymbol\eta}
    =f_{\boldsymbol\theta}(\vec q)\in\Omega$. 
    \STATE Compute the NLL loss
    $\mathcal L_{\mathrm{NLL}}$ in (\ref{NLL}).
    \STATE Update $\boldsymbol\theta$
    via backpropagation.
\ENDWHILE
\STATE \textbf{Output:} MDN parameters
$\boldsymbol\theta$.
\end{algorithmic}
\end{algorithm}

\subsection{MAP-based blind channel estimation}
After training, the learned probabilistic CKM provides location-specific channel statistics as prior information for subsequent blind channel estimation. 
Consider a single-user uplink orthogonal frequency-division multiplexing (OFDM) system with $K$ subcarriers. 
Over one channel coherence block, the received signal on the
$k$th subcarrier, denoted by $\mathbf y_{k}\in\mathbb C^{N\times 1}$, is given by
\begin{equation}\label{eq:received}
\mathbf y_k=\mathbf h_k x_k+\mathbf n_k,
\quad 1\leq k\leq K,
\end{equation}
where $\mathbf h_k=\sum_{l=1}^{L}
\alpha_l e^{-j2\pi f_k\tau_l}\mathbf a(\phi_l)$
denotes the channel vector on the $k$th
subcarrier with frequency offset $f_k$;
$x_k\in\mathcal X$ denotes the transmitted
symbol, with $\mathcal X$ being the modulation
constellation; and
$\mathbf n_k\sim\mathcal{CN}
(\mathbf 0,\sigma^2\mathbf I_N)$
denotes the additive Gaussian white noise. 
Let $\boldsymbol\xi=\{\mathbf z_l,\text{arg}(\alpha_l)\}_{l=1}^{L}$ denote the channel path parameters. 
Given the received signals $\mathbf Y=[\mathbf y_k]_{1\leq k \leq K}\in \mathbb{C}^{N\times K}$ and the user location $\mathbf q$, the MAP estimate of the path parameters is defined as
\begin{small}
\begin{equation}\label{eq:MAP9}
\hat{\boldsymbol\xi}
=\arg\max_{\boldsymbol\xi}\enspace
p(\boldsymbol\xi|\mathbf Y,\mathbf q).
\end{equation}
\end{small}%

According to Bayes' rule, the posterior distribution can be expressed as 
$p(\boldsymbol\xi|\mathbf Y,\mathbf q)
=\frac{p(\mathbf Y|\boldsymbol\xi,\mathbf q)
p(\boldsymbol\xi|\mathbf q)}
{p(\mathbf Y|\mathbf q)}$. 
Since $p(\mathbf Y|\mathbf q)$ is independent of $\boldsymbol\xi$, and the received signals are conditionally independent across subcarriers given $\boldsymbol\xi$, the MAP estimate in (\ref{eq:MAP9}) is equivalently obtained as
\begin{small}
\begin{equation}\label{eq:MAP}
\hat{\boldsymbol\xi}
=\arg\max_{\boldsymbol\xi}\enspace
\Bigl(
\prod_{k}p(\mathbf y_k|\boldsymbol\xi)
\Bigl)
p(\boldsymbol\xi|\mathbf q).
\end{equation}
\end{small}%

Since the transmitted symbols are unknown in blind channel estimation, the likelihood on each subcarrier is obtained by marginalizing over all possible transmitted symbols, given by 
$p(\mathbf y_k|\boldsymbol\xi)
=\sum_{x_k\in\mathcal X}
p(\mathbf y_k|\boldsymbol\xi,x_k)p(x_k)$, 
where
$p(\mathbf y_k|\boldsymbol\xi,x_k)
=\frac{1}{(\pi\sigma^2)^N}
\exp\left(
-\frac{\|\mathbf y_k-\mathbf h_k(\boldsymbol\xi)x_k\|_2^2}{\sigma^2}
\right)$.  
For the prior distribution, we assume that the path-level channel-knowledge vectors are independent and identically distributed (i.i.d.) according to $p(\mathbf z|\mathbf q)$, and that the path phases are i.i.d. uniformly distributed over $[0,2\pi)$.
Accordingly, the joint prior distribution is given by 
$p(\boldsymbol\xi|\mathbf q)=\prod_{l=1}^{L}
\frac{1}{2\pi}p(\mathbf z_l|\mathbf q)$. 
Substituting the likelihood $p(\mathbf y_k|\boldsymbol\xi)$ and prior distribution $p(\boldsymbol\xi|\mathbf q)$ into (\ref{eq:MAP}), the MAP estimation problem can be equivalently expressed in the negative logarithmic form as
\begin{small}
\begin{equation}\label{eq:blind_map}
\hat{\boldsymbol\xi}
=
\arg\min_{\boldsymbol\xi}\enspace
-\sum_{k=1}^{K}\ln
\Bigl(
\sum_{x_k\in\mathcal X}
p(\mathbf y_k|\boldsymbol\xi,x_k)p(x_k)
\Bigl)
-\sum_{l=1}^{L}
\ln p(\mathbf z_l|\mathbf q).
\end{equation}
\end{small}

The MAP optimization problem in (\ref{eq:blind_map}) is non-convex w.r.t. $\boldsymbol\xi$ and is approximately solved using the Adam optimizer with multiple random initializations. 
The solution yielding the lowest objective value is selected, and the estimated channel matrix $\hat{\mathbf H}$ is reconstructed from the resulting $\hat{\boldsymbol\xi}$. 
Due to the rotational symmetry of the modulation constellation $\mathcal X$, the blind channel estimation problem may exhibit a global phase ambiguity. To account for this ambiguity, we perform global phase alignment between the estimated and ground-truth channel matrices when evaluating the NMSE, by selecting the optimal phase rotation from $\Omega_{\mathcal X}$, where $\Omega_{\mathcal X}\triangleq\{\omega\in\mathbb C:|\omega|=1,\ \omega\mathcal X=\mathcal X\}$ denotes the set of constellation-preserving phase rotations. Accordingly, the channel estimation performance is evaluated in terms of the phase-aligned NMSE, defined as
$\mathrm{NMSE}=
\mathbb E\left[
\min_{\omega\in\Omega_{\mathcal X}}
\|\hat{\mathbf H}-\omega\mathbf H\|_F^2
\right]/\mathbb E\left[\|\mathbf H\|_F^2\right]$.

\section{3GPP model benchmark}

\begin{table*}[!h]
\centering
\caption{3GPP channel model for UMa Scenario \cite{3GPPchannel}.}
\label{tab:3gpp_model}
\scriptsize
\begin{tabular}{| c| c| c|l|}
\hline
\textbf{Parameter} 
& \textbf{Definition} 
& \textbf{Variable} 
& \quad\quad\quad\quad\quad\quad \quad\quad\quad\quad\quad\quad\quad\quad\textbf{Variable Generation}\\
\hline

\multirow{5}{*}{$\tau$} & 
\multirow{5}{*}{\makecell[l]{$\tau=$\\$-r_{\tau}(S)\mathrm{DS}(\vec{q},S)\ln(X_0),$\\ \\\text{with} $X_0\sim \text{Unif}(0,1)$}} &
\makecell{$r_{\tau}(S)$: delay\\scaling factor}
 & \quad\quad\quad\quad\quad\quad\quad\quad $r_{\tau}(S)=2.5\ (S=\mathrm{LoS}),\ 2.3\ (S=\mathrm{NLoS})$\\ \cline{3-4} 
 
& 
& \makecell{$\mathrm{DS}(\mathbf q,S)$:\\ delay spread}
& \makecell{$\log_{10}(\mathrm{DS}(\mathbf q,S))
\sim \mathcal N
(\mu_{\mathrm{DS}}(S),\sigma^2_{\mathrm{DS}}(S))$\\
$\mu_{\mathrm{DS}}(S)=
\begin{cases}
\begin{aligned}
&-6.955-0.0963\log_{10}(f_c),\\
&-6.28-0.204\log_{10}(f_c),
\end{aligned}\end{cases}$, $\sigma_{\mathrm{DS}}(S)=\begin{cases}\begin{aligned}
&0.66, S=\text{LoS}\\
 &0.39, S=\text{NLoS}\end{aligned}\end{cases}$}
\\ \cline{3-4} \hline


\multirow{4}{*}{$|\alpha|^2$} & \multirow{4}{*}{\makecell[l]{$|\alpha|^2=$\\$\mathrm{PL}^{-1}(\mathbf q,S)P(\tau,\mathbf q,S)$}}
&
\makecell{$\mathrm{PL}(\mathbf q,S)$:\\ large-scale\\ path loss}& 
\makecell[l]{ \quad\quad\quad\quad\quad\quad\quad\quad$\mathrm{PL}(\mathbf q,S)|_\text{dB}
\sim\mathcal N\left(\bar{\mathrm{PL}}(\mathbf q,S)|_\text{dB},\sigma_{\text{SF}}^2(S)\right)$\\
$ \bar{\text{PL}}(\vec{q},S)|_\text{dB} =\left\{
\begin{aligned}
&\begin{cases}
\bar{\text{PL}}_1(\vec{q},S)|_\text{dB},
&10~{\rm m}\le d(\mathbf q)\le \frac{48}{\lambda},\\
\bar{\text{PL}}_2(\vec{q},S)|_\text{dB}
&
\frac{48}{\lambda}<d(\mathbf q)\le5~{\text{km}},
\end{cases}, S=\text{LoS}\\
&32.4+20\log_{10}(f_c)+30\log_{10}\left(d(\mathbf q)\right), S=\text{NLoS}
\end{aligned}\right.$\\ 
  $\sigma_{\text{SF}}(S)=4 \text{dB} \enspace (S=\mathrm{LoS}), 7.8 \text{dB} \enspace (S=\mathrm{NLoS})$ \\
 $\bar{\text{PL}}_1(\vec{q},S)|_\text{dB}=28+22\log_{10}\!\left(d(\mathbf q)\right)+20\log_{10}(f_c)$ \\
 $\begin{aligned}
    \bar{\mathrm{PL}}_2(\vec q,S)|_{\mathrm{dB}}
    ={}28+40\log_{10}\!\left(d(\vec q)\right)
    +20\log_{10}(f_c)-9\log_{10}\!\left(
    (48/\lambda\right)^2+23.5^2)
\end{aligned}$
 } 
\\ \cline{3-4}

&
&
\makecell{$P(\tau,\vec{q},S)$:\\ relative \\path power}&
 \makecell[l]{\quad\quad\quad\quad\quad$\ln P(\tau,\mathbf q,S)
\sim\mathcal N\left(\ln P_0(\tau,\mathbf q,S),\Bigl(\frac{\ln10}{10}\zeta\Bigl)^2\right)$\\
$P_0(\tau,\vec{q},S)=\exp\left(-\tau\frac{r_{\tau}(S)-1}{r_{\tau}(S)\,\mathrm{DS}(\mathbf q,S)}\right)$; $\zeta=3$ dB}
\\ \hline

\multirow{10}{*}{$\phi$} & 
\multirow{10}{*}{\makecell[l]{$\phi=$\\ $\phi_{\text{LoS}}(\mathbf q)+X\phi'(\mathbf q,S)+Y_{\phi},$\\ \\\text{with }$X\sim\mathrm{Unif}\{1,-1\}$}} &
\makecell{$\phi_{\text{LoS}}(\mathbf q)$: LoS\\azimuth AoA}& calculated from the geometric relationship between the BS and user location
\\ \cline{3-4}


&  &\makecell[c]{$Y_{\phi}$: \\random variation}
& \makecell[l]{\quad\quad \quad\quad$Y_{\phi}\sim\mathcal N(0,(\frac{\text{ASA}(\vec{q},S)}{7})^2)$, $\text{with }\log_{10}(\mathrm{ASA}(\mathbf q,S))\sim \mathcal N \left(\mu_{\mathrm{ASA}}(S),\sigma_{\mathrm{ASA}}^2(S)\right)$\\
$\mu_{\mathrm{ASA}}(S)=\begin{cases}
\begin{aligned}
 &1.81,\\
 &2.08-0.27\log_{10}(f_c), 
 \end{aligned}
 \end{cases}$, 
 $\sigma_{\mathrm{ASA}}(S)=\begin{cases}
 \begin{aligned}
 &0.2, &S=\text{LoS}\\
 &0.11, & S=\text{NLoS}\end{aligned} \end{cases} $ }

\\ \cline{3-4}

&  &
\makecell{ $\phi'(\vec{q},S)$: azimuth\\ angular offset}& 
\makecell[l]{\quad\quad\quad\quad\quad\quad\quad\quad\quad\quad\quad$\phi'(\vec{q},S)=\frac{2(\mathrm{ASA}(\vec{q},S)/1.4)}{C_\phi(S)}$ \\
$C_\phi(S)=
\begin{cases}
\begin{aligned}
1.358\bigl(&1.1035-0.028K(\vec q)-0.002K^2(\vec q)+0.0001K^3(\vec q)\bigr),
\end{aligned}
& S=\mathrm{LoS}\\
1.358,
& S=\mathrm{NLoS}
\end{cases}$\\
$K(\vec q)[\text{dB}]\sim
\mathcal N(9,3.5^2),\quad S=\mathrm{LoS}$}
\\ \hline

\multirow{8}{*}{$\theta$} &
\multirow{8}{*}{\makecell[l]{
$\theta=$\\$\theta_{\text{LoS}}(\vec q,S)
+X\theta'(\vec q,S)+Y_{\theta}$}}
&
\makecell{$\theta_{\text{LoS}}(\vec q,S)$: LoS\\
elevation AoA}
&
calculated from the geometric relationship
between the BS and user location
\\ \cline{3-4}

&
&
\makecell[c]{$Y_{\theta}$:\\
random variation}
&
\makecell[l]{
\quad\quad\quad\quad\quad\quad $Y_{\theta}\sim\mathcal N \left(0,(\frac{\text{ZSA}(\vec q,S)}{7})^2\right)$, $\text{with }\log_{10}(\text{ZSA}(\vec q,S))\sim\mathcal N\left(\mu_{\text{ZSA}}(S),0.16^2\right)$\\
$\mu_{\mathrm{ZSA}}(S)=0.95 \enspace (S=\mathrm{LoS}), -0.3236\log_{10}(f_c)+1.512 \enspace ( S=\mathrm{NLoS})$
}
\\ \cline{3-4}

&
&
\makecell{$\theta'(\vec q,S)$: zenith \\angular offset}
&
\makecell[c]{ $\theta'(\vec q,S)=-\frac{\mathrm{ZSA}(\vec q,S)}{C_{\theta}(\vec q,S)}$\\
$C_{\theta}(\vec q,S)=
\begin{cases}
\begin{aligned}
1.282\bigl(&1.3086+0.0339K(\vec q)-0.0077K^2(\vec q)+0.0002K^3(\vec q)\bigr),
\end{aligned}
& S=\text{LoS}\\
1.282,
& S=\text{NLoS}
\end{cases}$}
\\ \hline

\end{tabular}
\end{table*}

To evaluate the proposed probabilistic CKM, we adopt the conventional 3GPP stochastic channel model as a benchmark. 
The 3GPP model specifies channel statistics for a given propagation scenario and LoS/NLoS state based on standardized statistical parameters and stochastic channel generation procedures. 
Some of these channel statistics depend on the Tx-Rx geometry, such as distance and angles. 
For a consistent comparison with the proposed probabilistic CKM, we express the existing 3GPP model in an equivalent location-conditional probabilistic form $p_{\text{3GPP}}(\vec{z}|\mathbf q)$ based on its original channel generation procedures. 
Let $S\in\{\text{LoS},\text{NLoS}\}$ denote the binary random variable representing the propagation state. 
By marginalizing over $S$, the resulting conditional distribution is 
\begin{small}
\begin{equation}
\begin{aligned}
p_{\text{3GPP}}(\vec{z}|\mathbf q)=
P_{\text{LoS}}(\mathbf q)p(\vec{z}|\mathbf q,\mathrm{LoS})+(1-P_{\text{LoS}}(\mathbf q))
p(\vec{z}|\mathbf q,\mathrm{NLoS}),
\end{aligned}
\end{equation}
\end{small}%
where $P_{\text{LoS}}(\mathbf q)$ denotes the LoS probability as a function of the Tx-Rx distance $d(\mathbf q)$, given by \cite{3GPPchannel}
\[P_{\mathrm{LoS}}(\vec{q})=\begin{cases}
1,
& d(\vec{q})\le 18~\mathrm{m},\\
\frac{18}{d(\vec{q})}
+\bigl(1-\frac{18}{d(\vec{q})}\bigl)\exp\bigl(-\frac{d(\vec{q})}{63}\bigl),
& d(\vec{q})>18~\mathrm{m}.
\end{cases}\]

Table~\ref{tab:3gpp_model} summarizes the 3GPP channel parameter models, based on which we derive the location-conditioned distribution for propagation state $S$ as follows.

\subsection{ Propagation delay}
Based on the delay model in Table~\ref{tab:3gpp_model},  
the propagation delay $\tau$ under condition $S$ can be modeled as an exponential distribution, given by 
\begin{equation}\label{pdf_tau}
p(\tau|\mathbf q,S)
=\text{Exponential}(r_{\tau}(S)\mathrm{DS}(\mathbf q,S)),
\end{equation}
where $\mathrm{DS}(\mathbf q,S)$ denotes the delay spread realization at location $\mathbf q$ under propagation state $S$, and $r_{\tau}(S)$ represents the delay scaling factor. Accordingly, the distribution parameters of $p(\tau|\mathbf q,S)$ in (\ref{pdf_tau}) are given by 
\[\boldsymbol\eta_\tau\triangleq\left\{\mathrm{DS}(\mathbf q,S),r_{\tau}(S)~|~ S\in \{\mathrm{LoS},\mathrm{NLoS}\}\right\}.\]

\subsection{Path power}
The path power $|\alpha|^2$ is determined by the large-scale path loss $\text{PL}(\vec{q},S)$ and the relative path power $P(\tau,\vec{q},S)$.
To obtain a tractable probabilistic representation for individual propagation paths, the normalization across multiple paths in calculating $P(\tau,\vec{q},S)$ is omitted. 
The resulting distribution of $|\alpha|^2$ is characterized by the following proposition.

\begin{proposition}\label{lemmaX01}
Assuming that the random variations $\text{PL}(\vec{q},S)$ and $P(\tau,\mathbf q,S)$ are statistically independent, the conditional distribution of path power $|\alpha|^2$ is lognormal, given by
\begin{small}
\begin{equation}\label{pdf_alpha}
\begin{aligned}
&p(|\alpha|^2\mid\tau,\mathbf q,S)=\\
&\mathrm{Lognormal}\!\Bigl( \ln P_0(\tau,\mathbf q,S)-a\cdot\bar{\text{PL}}(\vec{q},S),a^2(\sigma_{\text{SF}}^2(S)+\zeta^2)\Bigl), 
\end{aligned}
\end{equation}
\end{small}%
where $a=\frac{\ln 10}{10}$, and $P_0(\tau,\mathbf q,S)$, $\bar{\mathrm{PL}}(\vec{q},S)$, $\sigma_{\text{SF}}(S)$, and $\zeta$ denote the nominal relative path power, mean path loss, shadow-fading standard deviation, and path-power variation parameter, respectively, as specified in Table \ref{tab:3gpp_model}. 
\end{proposition}
\begin{pproof}
Please refer to Appendix~\ref{AA0}.
    $\hfill\blacksquare$
\end{pproof}
 
Accordingly, the distribution in (\ref{pdf_alpha}) is characterized by the following distribution parameter set 
\[\boldsymbol{\eta}_{|\alpha|^2}\triangleq
\{\bar{\mathrm{PL}}(\mathbf q,S),
\sigma_{\text{SF}}(S),
P_0(\tau,\vec{q},S),
\zeta~|~\ S\in \{\mathrm{LoS},\mathrm{NLoS}\}
\}.\] 

\subsection{Path angle}
To obtain explicit distributions of the path angles $\phi$ and $\theta$, the dependence of their angular
offsets on the relative path power $P(\tau,\vec q,S)$ is neglected. 
The resulting distributions are expressed as two-component Gaussian mixtures, given by
\begin{small}
\begin{equation}\label{pdf_phi}
\begin{aligned}
&p(\phi|\vec{q},S)=0.5\mathcal N\!\left(\phi_{\text{LoS}}(\mathbf q)+\phi'(\vec{q},S),(\text{ASA}(\vec{q},S)/7)^2\right)\\
&\quad\quad\quad\quad+
0.5\mathcal N\!\left(\phi_{\text{LoS}}(\mathbf q)-\phi'(\vec{q},S),(\text{ASA}(\vec{q},S)/7)^2\right),
\end{aligned}
\end{equation}
\end{small}%
\begin{small}
\begin{equation}\label{pdf_theta}
\begin{aligned}
p(\theta|\vec q,S)
&=0.5\mathcal N\!\left(
\theta_{\mathrm{LoS}}(\vec q)+\theta'(\vec q,S),
\left(\text{ZSA}(\vec q,S)/7\right)^2
\right)\\
&+0.5\mathcal N\!\left(
\theta_{\mathrm{LoS}}(\vec q)-\theta'(\vec q,S),
\left(\text{ZSA}(\vec q,S)/7\right)^2
\right).
\end{aligned}
\end{equation}
\end{small}%

Here, $\phi_{\mathrm{LoS}}(\vec q)$ and $\theta_{\mathrm{LoS}}(\vec q)$ denote the geometric LoS azimuth and elevation angles, respectively, while $\phi'(\vec q,S)$ and $\theta'(\vec q,S)$ denote the corresponding angular offsets.
Furthermore, $\text{ASA}(\vec q,S)$ and $\text{ZSA}(\vec q,S)$ denote the azimuth and zenith angle spreads of arrival, respectively, as specified in Table~\ref{tab:3gpp_model}.
The resulting conditional angle distributions are characterized by the parameter sets
\begin{equation}
\begin{aligned}
&\boldsymbol{\eta}_{\phi}
\triangleq \left\{ \phi_{\text{LoS}}(\mathbf q), \text{ASA}(\vec{q},S), \phi'(\vec{q},S)~|~  S\in \{\mathrm{LoS},\mathrm{NLoS}\} \right\},\\
&\boldsymbol\eta_\theta
\triangleq
\big\{
\theta_{\text{LoS}}(\vec q),
\text{ZSA}(\vec q,S),
\theta'(\vec q,S)
\mid S\in \{\mathrm{LoS},\mathrm{NLoS}\}
\big\}.
\nonumber
\end{aligned}
\end{equation}

With the large-scale channel parameters treated as given
at each location and propagation state, and by assuming
conditional independence of the path angles from the
delay, path power, and each other, the joint distribution
of the channel knowledge $\mathbf z$  under propagation state $S$ is given by
\begin{equation}
\begin{aligned}
p(\mathbf z|\mathbf q,S)
\approx p(\tau|\mathbf q,S)
p(|\alpha|^2|\tau,\mathbf q,S) p(\phi|\mathbf q,S)p(\theta|\mathbf q,S).
\end{aligned}
\end{equation}

\section{Simulation Results}
\subsection{Simulation Settings}
In the simulation, we evaluate the performance of the proposed CKM construction methods based on a representative scenario from the CKMImageNet dataset \cite{wu2025ckmimagenet}. 
The selected scenario covers an area of $400\,\mathrm{m}\times400\,\mathrm{m}$ and is discretized with a $2\,\mathrm{m}\times2\,\mathrm{m}$ spatial grid, resulting in $|\mathcal C|=9148$ valid non-building locations. 
To characterize the channel variations, the scatterer positions are set to vary across 100 time slots in the RT simulator. 
For each time slot, RT simulations are performed at all valid grids to obtain the corresponding channel realizations, each consisting of $L=5$ propagation paths.
The path-level channel knowledge includes the path power $|\alpha|^2$, delay $\tau$, and azimuth AoA $\phi$. 
Among the $|\mathcal C|=9148$ non-building valid grids, 30\% are randomly
selected as observed grids
($|\mathcal C_s|=2744$), among which 90\% are
used for training
($|\mathcal C_{\mathrm{train}}|=2469$)
and the remaining 10\% for testing.
The remaining 70\% unobserved grids are used
to evaluate the CKM reconstruction performance. 
A GMM with $I=5$ is considered, where the covariance matrix of each component is assumed to be diagonal. 
The detailed experimental configurations for the two construction methods are summarized in Table~\ref{tab:dnn_config}, as detailed below.

The pre-estimated distribution parameters $\boldsymbol\eta$ are first normalized to mitigate the scale differences among different types of parameters. Specifically, the mean parameters are normalized via min-max scaling, where the mean parameters are linearly normalized by using the fixed ranges of $[-250,-50]$ dB for path power, $[10^{-8},9\times10^{-6}]$ s for delay, and $[-180^\circ,180^\circ]$ for azimuth AoA.
The variance parameters are transformed using logarithm and then normalized. 
 A fully connected DNN, denoted by $\textbf{DNN-Reg}$, is adopted. 
 To improve both parameter regression accuracy and distribution modeling accuracy, the loss function is defined as
\begin{equation}\label{eq:cross}
\mathcal L_{\mathrm{Reg}}
=
\mathcal L_{\mathrm{NMSE}}
+
0.01\mathcal L_{\mathrm{CE}},
\end{equation}
where $\mathcal L_{\mathrm{CE}}
=-\frac{1}{M}\sum_{m=1}^{M}
\log p_{\hat{\boldsymbol\eta}}(\tilde{\vec z}_m|\vec q)$ denotes the cross-entropy loss, computed by generating 64 Monte Carlo channel-knowledge samples from the pre-estimated GMM $p_{\boldsymbol\eta}(\vec{z}|\vec{q})$ and evaluating their average NLL under the predicted GMM $p_{\hat{\boldsymbol\eta}}(\vec{z}|\vec{q})$. 
        Unlike the regression method, MDN uses the dataset $\mathcal S_{\text{train}}$ as the training data. 
        The channel-knowledge samples are normalized by using the same fixed physical ranges as those used for normalizing the GMM mean parameters in DNN-Reg.

\begin{table}[!h]
\centering
\caption{Configurations of DNN-Reg and MDN}
\begin{tabular}{c|c|c}
\hline
\textbf{Category} & \textbf{DNN-Reg} & \textbf{MDN} \\  \hline
Training data & $\mathcal{D}_{\text{train}}$ & $\mathcal{S}_{\text{train}}$ \\ 
Input dimension & 2 & 2 \\ 
Output dimension & $7I=35$ & $7I=35$ \\ 
Hidden layers & 3 & 2 \\ 
Neurons per hidden layer & 256,256,128 & 128,128 \\
Activation function & SiLU & ReLU \\ 
Optimizer & AdamW & AdamW \\ 
Learning rate & $2\times10^{-4}$ & $2\times10^{-4}$ \\
Weight decay & $10^{-4}$ & $10^{-4}$ \\ 
Training epochs &600 & 2500 \\ 
Loss function & $\mathcal L_{\mathrm{Reg}}$ in (\ref{eq:cross}) & $\mathcal L_{\mathrm{NLL}}$ in (\ref{NLL}) \\ \hline
\end{tabular}
\label{tab:dnn_config}
\end{table}

\begin{figure*}[b] 
  \centering
  \includegraphics[width=0.8\textwidth]{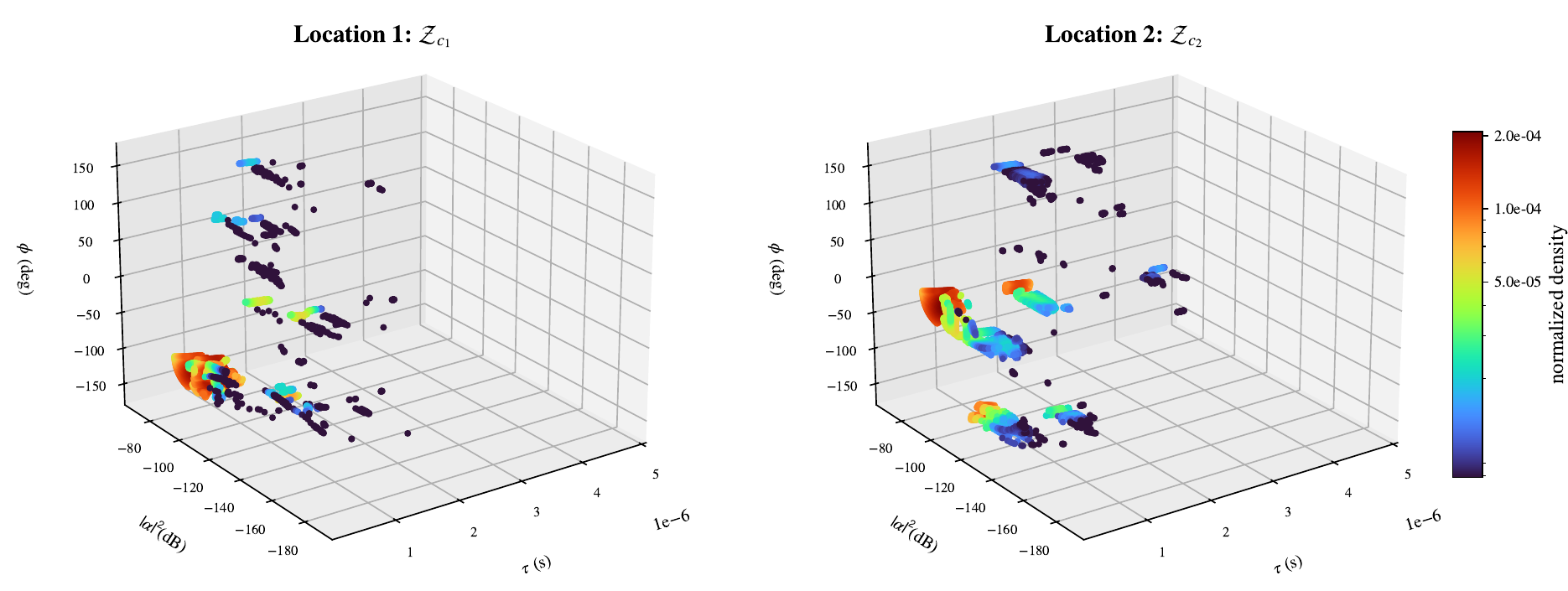}
  \caption{Visualization of location-specific channel-knowledge sample sets $\mathcal Z_{c_1}$ and $\mathcal Z_{c_2}$ at two proxy locations.}
  \label{3Dmix}
\end{figure*}

For MAP-based blind channel estimation, the ground-truth path parameters are obtained from the CKMImageNet dataset.
Specifically, the path power, delay, and azimuth AoA are directly taken from the dataset, while the path phases are independently generated following $\text{Unif}(0,2\pi)$. 
The resulting path parameters are used to construct the ground-truth channel matrix and generate the received signals with QPSK modulation and additive Gaussian noise. 
The evaluation locations are randomly selected from the unobserved grids in the CKMImageNet dataset. 
For each evaluation location and SNR, multiple Monte Carlo trials are conducted, and the expectations are evaluated empirically
over all evaluation locations and trials. 
 The specific simulation parameters for MAP-based channel estimation are summarized in
Table~\ref{tab:blind_ce_parameters}.

\begin{table}[!h]
\centering
\caption{Parameter settings for MAP channel estimation.}
\label{tab:blind_ce_parameters}
\begin{tabular}{c|c}
\hline
\textbf{Parameter} & \textbf{Setting} \\
\hline
BS antenna array & 32-element ULA \\
Number of paths $L$ & 5 \\
Number of subcarriers $K$ & 64 \\
Subcarrier spacing $\Delta f$ & 30 kHz \\
Modulation & QPSK \\
MAP optimizer & Adam \\
Learning rate & 0.01 \\
MAP random restarts & 8 \\
Maximum iterations per MAP restart & 500 \\
Early-stopping relative threshold & $10^{-5}$ \\
Number of evaluation locations & 90 \\
Monte Carlo trials per location & 120 \\
\hline
\end{tabular}
\end{table}

\subsection{Simulation Results}

Fig.~\ref{3Dmix} shows the channel-knowledge sample sets $\mathcal Z_{c_1}$ and $\mathcal Z_{c_2}$ at two grids. 
Each point represents an individual channel-knowledge sample, with its color indicating the normalized local density estimated
using kernel density estimation (KDE).
The channel samples are concentrated around several dominant regions, rather than being uniformly distributed, indicating strong structural correlations among the channel parameters. 
Moreover, the two locations exhibit distinct distribution patterns and dominant propagation clusters. 
These results reveal the strong location dependency and structural correlations of channel knowledge, motivating the probabilistic CKM for characterizing dynamic propagation environments.

\begin{figure}[!h] 
  \centering
  \subfigure[]{
  \includegraphics[width=0.6\columnwidth]{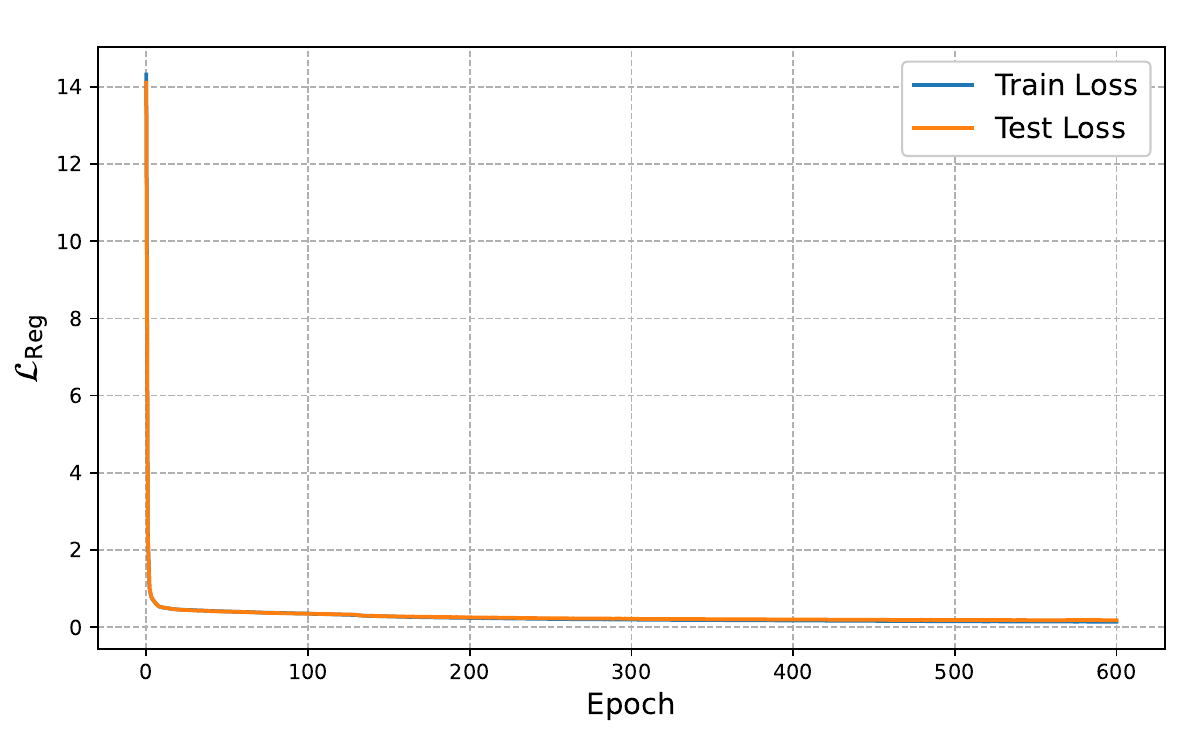}}
   \subfigure[]{
  \includegraphics[width=0.6\columnwidth]{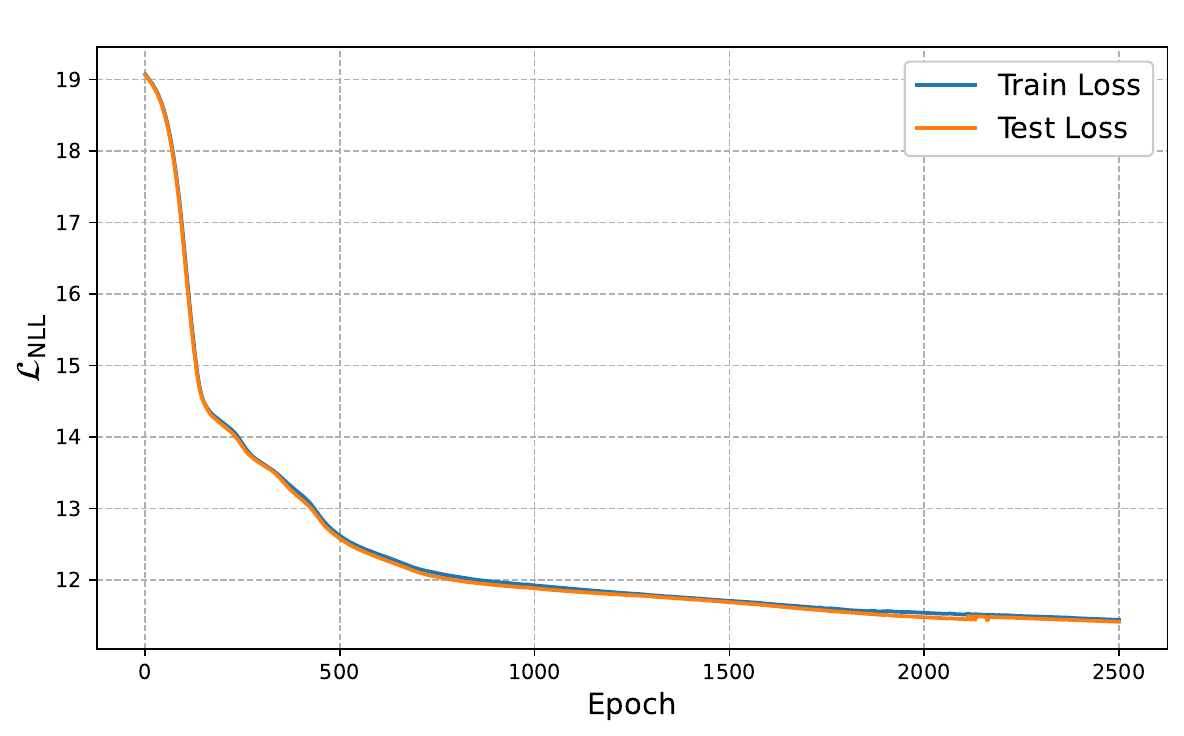}}
  \caption{Training and test loss curves for (a) DNN-Reg; (b) MDN.}
  \label{loss}
\end{figure}

Fig.~\ref{loss} shows the loss curves $\mathcal{L}_{\text{Reg}}$ and $\mathcal{L}_{\text{NLL}}$ of the DNN-Reg and MDN, respectively. 
 It can be observed that, for both models, the training and test losses gradually decrease and eventually converge as the number of epochs increases, demonstrating stable optimization during the training process. Moreover, the test losses exhibit trends consistent with their corresponding training losses without significant divergence, indicating that both models achieve good generalization to unseen locations. 
These results demonstrate the effectiveness of both DNN-Reg and MDN for CKM construction.

\begin{table}[!h]
\centering
\renewcommand{\arraystretch}{1.4}
\caption{Average NLLs achieved by different CKM construction methods and the 3GPP channel model.}
\label{tab:nmse_compare}
\begin{tabular}{c|c}
\hline
\bf{Method} &  Average NLL in (\ref{eq:nll})\\
\hline
3GPP model & 42.93\\
DNN-Reg & 18.49\\
MDN & \bf{11.647}\\
\hline
\end{tabular}
\end{table}

Table~\ref{tab:nmse_compare} compares the average NLLs of DNN-Reg, MDN, and the 3GPP stochastic channel model.
Both proposed CKM construction approaches achieve lower NLL values than the conventional 3GPP channel model.  
Specifically, MDN achieves a 72.9\% reduction in NLL, while DNN-Reg yields a 56.9\% reduction compared with the 3GPP baseline. 
Regression for distribution parameters provides a simple and flexible solution for CKM construction, whereas MDN further improves the distribution learning accuracy. 
Overall, these results indicate that the probabilistic CKM offers a more accurate characterization of channel statistics than the conventional 3GPP stochastic channel model. 

\begin{figure}[!h] 
  \centering
  \includegraphics[width=0.62\columnwidth]{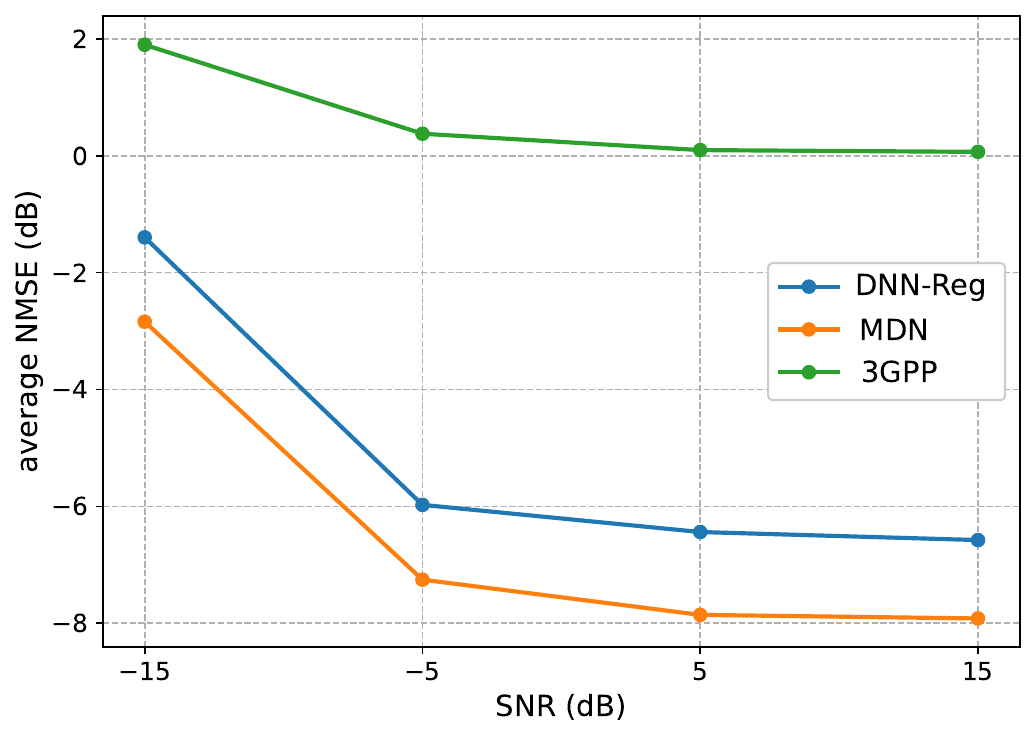}
  \caption{Channel estimation performance with priors from the probabilistic CKM and the 3GPP stochastic channel model.}
  \label{fig:blind_channel_estimation}
\end{figure}

Fig.~\ref{fig:blind_channel_estimation} compares the channel estimation NMSEs using the channel priors derived from the proposed probabilistic CKMs and the conventional 3GPP model. 
Both probabilistic CKM methods consistently
outperform the conventional 3GPP channel model over the
considered SNR range, with MDN achieving the lowest channel estimation NMSE. 
For example, at an SNR of 15 dB, MDN and DNN-Reg achieve
NMSEs of approximately $-7.9$ dB and $-6.6$ dB,
respectively, compared with $0.1$ dB for the conventional
3GPP channel model, corresponding to NMSE reductions
of 8.0 dB and 6.7 dB, respectively. 
These results demonstrate  the advantage of the proposed probabilistic CKM over conventional stochastic channel models in supporting downstream channel estimation through location-specific channel prior knowledge.

\section{Conclusion}

In this paper, we proposed the probabilistic CKM framework to overcome the limitations of deterministic CKM in characterizing dynamic and uncertain environments. Theoretical analysis established that conditioning on user location reduces the uncertainty in channel knowledge compared with the conventional stochastic channel models. 
To construct the probabilistic CKM from sparse observations,
we adopted a compact GMM-based representation
and investigated two learning methods, namely regression
for distribution parameters and MDN-based learning. 
We further investigated MAP-based blind channel estimation
using the probabilistic CKM as prior information and derived
an explicit probabilistic formulation of the 3GPP stochastic
channel model for comparison. 
Simulation results showed that the probabilistic CKM can more accurately characterize the channel variations in dynamic environments than the conventional 3GPP channel model. 
Furthermore, it improved MAP-based blind channel estimation performance compared with the 3GPP channel
model by providing more informative location-specific channel prior knowledge.

\begin{appendices}

\section{ PROOF OF THEOREM \ref{lemma01}}\label{AA}

By substituting (\ref{distribution_90}) into (\ref{E2}), the unconditional entropy $H(\mathbf{z})$ can be rewritten as
\begin{small}
\begin{equation}\label{w2}
\begin{aligned}
H(\mathbf{z}) 
&= - \int \int p(\mathbf{z}|\mathbf{q})p(\mathbf{q})
\log p(\mathbf{z}) \, d\mathbf{q}d\mathbf{z} \\
&\overset{(a)}{=} - \int \int p(\mathbf{z},\mathbf{q})
\log p(\mathbf{z}) \, d\mathbf{q}d\mathbf{z},
\end{aligned}
\end{equation}
\end{small}%
where $\overset{(a)}{=}$ follows from $p(\mathbf{z},\mathbf{q})= p(\mathbf{z}|\mathbf{q})p(\mathbf{q})$. 
The average conditional entropy over all locations is given by
\begin{small}
\begin{equation}\label{w3}
\begin{aligned}
\mathbb{E}_{\mathbf{q}}
\left[
H(\mathbf{z}|\mathbf{q})
\right]
&=
\int
H(\mathbf{z}|\mathbf{q})
p(\mathbf{q})
d\mathbf{q}
\\
&=
-\int\int
p(\mathbf{z}|\mathbf{q})
p(\mathbf{q})
\log p(\mathbf{z}|\mathbf{q})
d\mathbf{z}d\mathbf{q}
\\
&\overset{(a)}{=}
-\int\int
p(\mathbf{z},\mathbf{q})
\log p(\mathbf{z}|\mathbf{q})
d\mathbf{z}d\mathbf{q}.
\end{aligned}
\end{equation}
\end{small}%

The difference between $H(\mathbf{z})$ in (\ref{w2}) and $\mathbb{E}_{\mathbf{q}}\left[H(\mathbf{z}|\mathbf{q})\right]$ in (\ref{w3}) is thus expressed as
\begin{small}
\begin{equation}\label{w4}
\begin{aligned}
H(\mathbf{z})-\mathbb{E}_{\mathbf{q}}\left[H(\mathbf{z}|\mathbf{q})\right]
&=
\int\int p(\mathbf{z},\mathbf{q})
\log
\frac{p(\mathbf{z}|\mathbf{q})}{p(\mathbf{z})}
\,d\mathbf{z}d\mathbf{q}\\
&\overset{(a)}{=}
\underbrace{\int\int p(\mathbf{z},\mathbf{q})
\log
\frac{p(\mathbf{z},\mathbf{q})}
{p(\mathbf{z})p(\mathbf{q})}
\,d\mathbf{z}d\mathbf{q}}_{I(\mathbf{z};\mathbf{q})},
\end{aligned}
\end{equation}
\end{small}%
where $I(\mathbf{z};\mathbf{q})$ is the mutual information
between $\mathbf{z}$ and $\mathbf{q}$. 
By definition, $I(\mathbf{z};\mathbf{q})$ is non-negative, i.e., $I(\mathbf{z};\mathbf{q})\geq0$, with equality if and only if
$\mathbf{z}$ and $\mathbf{q}$ are statistically independent. 
In practical scenarios, the channel knowledge vector $\mathbf{z}$ is
location-dependent due to spatially varying propagation paths, blockage,
reflection, and scattering environments. Thus, when $\mathbf{z}$ and $\mathbf{q}$ are statistically dependent, we have 
$I(\mathbf{z};\mathbf{q})>0$. This directly yields
\begin{equation}
H(\mathbf{z})> \mathbb{E}_{\mathbf{q}}
\left[H(\mathbf{z}|\mathbf{q})\right].
\end{equation}

\section{ PROOF OF PROPOSITION \ref{lemmaX01}}\label{AA0}
Taking the natural logarithm of the path power in Table \ref{tab:3gpp_model} yields
\begin{equation}
\ln |\alpha|^2=\ln \mathrm{PL}^{-1}(\mathbf q,S)+\ln P(\tau,\mathbf q,S).
\end{equation}

According to the definition of $\mathrm{PL}(\mathbf q,S)$ in Table \ref{tab:3gpp_model}, we have
\begin{small}
\begin{equation}\label{PB0}
\ln \mathrm{PL}^{-1}(\mathbf q,S)
\sim
\mathcal N
\Bigl(-a\bar{ \mathrm{PL}}(\mathbf q,S)|_{\text{dB}}, \bigl( a\cdot\sigma_{\text{SF}}(S)\bigl)^2
\Bigl),
\end{equation}
\end{small}%
where $a=\frac{\ln 10}{10}$. 
Assuming that $\text{PL}(\mathbf q,S)$ and $P(\tau,\mathbf q,S)$ are statistically independent, $\ln |\alpha|$ follows a Gaussian distribution according to (\ref{PB0}) and $P(\tau,\mathbf q,S)$ defined in Table \ref{tab:3gpp_model}, i.e.,
\begin{equation}
\ln |\alpha|^2
\sim \mathcal N
\left(\mu_{\alpha}(\tau,\mathbf q,S),\sigma_{\alpha}^2(S)\right),
\end{equation}
where
$\mu_{\alpha}(\tau,\mathbf q,S)=\ln P_0(\tau,\vec{q},S)-a\bar{ \mathrm{PL}}(\mathbf q,S)|_{\text{dB}}$, 
and
$\sigma^2=a^2(\sigma^2_{\text{SF}}(S)+\zeta^2)$. 
Consequently, the path power follows a lognormal distribution as
\begin{equation}
|\alpha|^2
\sim
\mathrm{Lognormal}
\left(
\mu_{\alpha}(\tau,\mathbf q,S),
\sigma_{\alpha}^2(S)
\right).
\end{equation}

\end{appendices}

\bibliographystyle{IEEEtran}
\bibliography{./header_short,./bibliography1}

\end{document}